\documentclass[sigconf,screen]{acmart}
\usepackage{amsmath}
\usepackage{mathtools}
\usepackage{graphicx}
\usepackage{xcolor}
\usepackage{algorithm}
\usepackage{algorithmic}
\usepackage{float}
\usepackage{multirow}

\AtBeginDocument{%
  }

\setcopyright{cc}
\setcctype{by-nc-nd}
\copyrightyear{2027}
\acmYear{2027}
\acmDOI{10.1145/3856830.3876408}
\acmConference[CHI '27]{the 2027 CHI Conference on Human Factors in Computing Systems}{May 10--14, 2027}{Pittsburgh, PA, USA}
\acmBooktitle{Proceedings of the 2027 CHI Conference on Human Factors in Computing Systems (CHI '27), May 10--14, 2027, Pittsburgh, PA, USA}
\acmISBN{979-8-4007-3071-9/2027/05}
\graphicspath{{Figures/}}

\begin{document}

\title[DtDTree: From Debate to Decision]{DtDTree: From Debate to Decision through Interactive Conflict-Centered LLM Debate Trees}
\author{Lan Luo}
\affiliation{%
  \institution{The Hong Kong University of Science and Technology (Guangzhou)}
  \department{Computational Media and Arts}
  \city{Guang Zhou}
  \country{China}}
\affiliation{%
  \department{Department of Computer Science and Technology}
  \institution{Tsinghua University}
  \city{Beijing}
  \country{China}}
\email{lluo476@connect.hkust-gz.edu.cn}

\author{Yuqi Liang}
\affiliation{%
  \department{Computational Media and Arts}
  \institution{Hong Kong University of Science and Technology (Guangzhou)}
  \city{Guangzhou}
  \country{China}}
\email{yliang379@connect.hkust-gz.edu.cn}

\author{Shiyi Wang}
\affiliation{%
  \department{Academy of Arts \& Design}
  \institution{Tsinghua University}
  \city{Beijing}
  \country{China}}
\email{shiyi-wa23@mails.tsinghua.edu.cn}

\author{Jie Cai}
\authornote{Corresponding author.}
\affiliation{%
  \department{College of Software}
  \institution{Nankai University}
  \city{Tianjin}
  \country{China}}
\email{jie.cai1@outlook.com}

\author{Chun Yu}
\affiliation{%
  \department{Department of Computer Science and Technology}
  \institution{Tsinghua University}
  \city{Beijing}
  \country{China}}
\email{chunyu@tsinghua.edu.cn}

\author{Pan Hui}
\affiliation{%
  \department{Computational Media and Arts}
  \institution{The Hong Kong University of Science and Technology}
  \city{Hong Kong}
  \country{China}}
\affiliation{%
  \institution{The Hong Kong University of Science and Technology (Guangzhou)}
  \city{Guangzhou}
  \country{China}}
\email{panhui@ust.hk}

\begin{abstract}
Deliberate decision making often involves conflict among competing perspectives, criteria, and values. While prior HCI work has examined collaborative decision-making, less is known about how individuals can navigate conflict in the process. This gap is increasingly important as LLMs become everyday decision support. To address it, we present DtDTree, a human-in-the-loop decision support framework informed by cognitive conflict theory. DtDTree combines structured debate tree across two LLMs to surface competing perspectives and organize evolving arguments into an inspectable structure. Through a within-subject comparative study with 24 parents across three conditions, we evaluate DtDTree against both direct LLM consultation and a single-LLM version of DtDTree. Our results show that DtDTree supports more diverse and better-structured deliberation around conflicting perspectives across two underlying LLMs. It also surfaces a broader range of arguments and supports a higher-quality process. These findings highlight the value of externalizing conflict to broaden users’ consideration of possibilities.
\end{abstract}



\maketitle

\section{Introduction}
Deliberate decision making often requires people to work through conflict rather than retrieve a single correct answer. Such conflict can play a constructive role by prompting people to reconsider assumptions, compare competing interpretations, and reflect deeply before committing to a choice \cite{parayitam2011too,paul2004collective,woods2012using}. Decision makers must weigh competing arguments \cite{eriksen2018getting}, revisiting assumptions \cite{glockner2008modeling,schweiger1989experiential}, and clarifying what matters \cite{pachur2015domain,betsch200914} before committing to a choice. People therefore often need support for accessing information, but also for organizing, comparing, and interrogating multiple perspectives in complex domains such as healthcare \cite{mastrianni2025beyond,draaisma2021impact,yang2023harnessing}, business \cite{cook2016australian,giraud2021sparring,10.1145/3544549.3583835}, and beyond \cite{green2021algorithmic,li2025metaagents}. However, existing HCI work on conflict has largely emphasized interpersonal disputes and conflict resolution \cite{chun2025conflictlens, shaikh2024rehearsal, cai2023understanding}, rather than how individuals work through conflicting perspectives throughout the decision-making process. This gap calls for interactive systems that can dynamically surface, organize, and compare multiple viewpoints as deliberation unfolds.

Recent Large Language Models (LLMs) have shown promise as tools for decision support \cite{eigner2024determinants,chiang2024enhancing}, allowing users to ask open-ended questions in natural language. Their ability to synthesize information \cite{da2024automated, zhou2025llm}, generate multiple perspectives \cite{park2025thinking, zhang2025ambiguity, liu2025personaflow}, and respond interactively \cite{cheng2025oak, aodeng2025asktable, aodeng2025inreactable} makes them especially appealing for complex decisions that do not have a single correct answer. In practice, people turn to LLMs to retrieve information~\cite{labruna2025retrieve,peng2023embedding}, seek advice~\cite{schneiders2025objection,awasthi2025resumegenai,wester2024exploring}, compare options~\cite{kim2024not,nair2025flow}, and decide how to proceed in uncertain situations~\cite{seo2026assumptions}.

When comparing options, users may still be deciding which considerations matter to them. An LLM can support this process by asking clarifying questions, an approach demonstrated in prior work on ambiguous programming requests~\cite{mu2024clarifygpt}. As users weigh the resulting options, a consideration raised later in the conversation may challenge a reason given earlier. To assess that challenge, users need to find the earlier argument and examine the two together. In an exploratory information-seeking study, Jiang et al.~\cite{jiang2023graphologue} observed that users repeatedly scrolled through linear LLM conversations to recover earlier information. This motivates examining how an interface can help users trace disagreements across turns and return to a particular argument for further exploration.
These gaps motivate the following research question: how can LLM-based interactive systems support individuals during deliberative decision-making?

To better support individual deliberate decision making, we first conducted a formative interview study to understand how people make decisions in everyday life and how conversational LLMs are used when exploring such decisions. The study revealed several tensions in current one-to-one LLM interaction, including limited support for making conflict explicit, comparing arguments over time, and preserving users’ evaluative agency. To help users revisit and compare competing arguments across turns, the research team chose a persistent tree representation that explicitly links opposing arguments. Motivated by these findings, we explore debate as an interaction structure for LLM-based decision support. This choice is informed by cognitive conflict theory, which suggests that engaging with competing viewpoints can stimulate deeper reflection and re-evaluation \cite{braasch2020role, baron1991positive}. By making disagreement explicit and persistent, debate can help users inspect competing perspectives rather than receiving a single synthesized recommendation. We present DtDTree, a human-in-the-loop system that takes a user’s question as input and organizes the resulting pro and con arguments into an interactive tree that shows how the arguments relate to one another.

Technically, DtDTree combines two LLMs that debate from opposing stances with a moderator that incrementally organizes the resulting arguments into a persistent Debate-to-Decision Tree. This representation externalizes conflict as an inspectable structure, allowing arguments to be revisited, compared, and extended over time rather than remaining embedded in linear chat history. Instead of treating the user as a passive recipient of model-generated advice, DtDTree keeps the user in an active evaluative role by allowing them to inspect argument nodes, respond through node-level feedback, and thereby steer how the debate expands. In this way, DtDTree couples LLM-based generation with human judgment to support deliberation around competing perspectives rather than direct answer delivery.

In this paper, we make three contributions. 
First, through a formative interview study, we identify a key gap in current LLM-based decision support. Although LLMs can provide useful advice, they offer limited support for helping users work through conflict over time. 
Second, we present DtDTree, a human-in-the-loop interface in which a persistent debate tree serves not only as a representation of opposing LLM arguments, but also as a steering interface through which node-level user feedback shapes subsequent rounds of generation.
Third, through the design and evaluation of DtDTree, we show how graph structure and user feedback can be combined to support conflict-centered deliberation, and we derive design implications for future LLM-based decision-support interfaces.

\section{Related Work}
\subsection{LLM-Supported Decision Making}
Existing HCI research has explored LLMs and related AI systems as tools for decision support in several ways. A large body of work focuses on advice \cite{10.1145/3719160.3736611, 10.1145/3706598.3713470}, recommendation \cite{10.1145/3719160.3737635,10.1145/3706599.3719960,10.1145/3708359.3712074}, explanation \cite{okoso2025expressions,ferguson2024explanation}, and appropriate reliance in human-AI decision processes \cite{cao2024designing}, examining how AI suggestions shape users' judgments \cite{schroeder2024can}, trust \cite{pareek2025s,nesset2021transparency}, calibration \cite{yang2023harnessing}, and fairness \cite{yurrita2025towards}. Other work has begun to support more reflective forms of decision-making \cite{dubiel2024hey} by using proactive feedback to prompt users to revisit and reconsider their choices. Beyond individual decision support, HCI research has also investigated collaborative and collective decision making with AI, including stakeholder deliberation \cite{zhang2023deliberating}, team coordination \cite{mastrianni2025beyond,papachristou2025leveraging,de2025amplifying}, and multi-party judgment and negotiation \cite{li2025metaagents,yokoyama2025examination}.

Together, these efforts demonstrate that LLMs can play an important role in supporting human decision-making. At the same time, much of the work on LLM decision support for individual users still relies on linear conversational interaction and focuses on recommendations and explanations \cite{reicherts2025ai}. While such systems can be useful for guiding users toward options or helping them reflect on choices \cite{dubiel2024hey}, they typically do not treat conflict itself as a primary object of interaction or support users in working through competing arguments over time. This is a limitation for \textbf{deliberate} decision making, where users must work through conflicting perspectives, compare arguments over time, and remain actively involved in forming their own rationale for action. 
Our work addresses this gap by focusing on \textbf{individual deliberate decision making}, investigating interfaces support for engaging with conflicting arguments, revisiting their evolving relations, and constructing a personal decision rationale rather than receiving a single recommended answer.

\subsection{Graph-Based Interfaces for LLM Content} 
Rather than treating LLM interaction as a purely conversational experience \cite{wen2024perception,zhang2025simulation}, recent systems explore graph-based interfaces that externalize generated structure into visible and manipulable forms. These interfaces support inspecting structural relationships \cite{shi2025dxhf,coscia2025ongoal}, navigating interconnected content \cite{gorniak2024vizability,zamfirescu2025beyond}, 
and locally manipulating parts of the generated structure \cite{zhang2025neurosync,shankar2025steering,chung2024patchview}. 
Across these systems, the core design move is not simply to visualize output, but to make relationships within model-generated content available for interaction \cite{tian2025respark,ozawa2025remigraph}. Some of this work primarily supports exploration and sensemaking by helping users inspect concepts, dependencies, goals, and memory traces through connected views rather than sequential chat responses \cite{jiang2023graphologue,kim2025codevoyager,coscia2025ongoal}.

A more directly relevant line of work treats structured representations as intermediate artifacts for steering, verification, and local revision. In these systems, structure becomes a control surface through which users can inspect intermediate states, modify local components, and guide generation more incrementally than in standard chat interfaces. Prior work has enabled users to directly revise model-interpreted task structures \cite{zhang2025neurosync}, debug and refine semantic processing pipelines \cite{shankar2025steering}, manipulate generated elements through visual structures rather than repeated prompt rewriting \cite{chung2024patchview}, and monitor or verify intermediate procedures through explicit decomposition \cite{xie2024waitgpt,kazemitabaar2024improving}. Much of this work has examined tasks such as programming~\cite{kim2025codevoyager}, data analysis~\cite{freund2025flowco,kazemitabaar2024improving}, and creative authoring. For deliberation, argument-mapping systems offer complementary precedents for organizing competing viewpoints. gIBIS represents issues, positions, and supporting or opposing arguments in a typed network~\cite{conklin1988gibiscscw}. Kialo organizes discussion into a hierarchy of claims and their supporting or opposing claims~\cite{kialo_pro_con_example}. DtDTree brings these ideas together by organizing LLM-generated arguments under opposing stances, linking conflicting arguments across branches, and using feedback on individual arguments to guide which parts of the tree expand in subsequent rounds.

\subsection{Family Education as a Research Context}
Family education is a consequential site of everyday decision making \cite{10.1145/3706598.3713341,dornbusch1990family}. Parents repeatedly make decisions about schooling, extracurricular activities, learning habits, and family communication around children’s education, often balancing competing considerations such as academic concerns \cite{dornbusch1990family}, children’s interests \cite{fineman2016taking}, emotional well-being \cite{paez2020analysis}, financial resources \cite{kim2017review}, and negotiation among family members \cite{kozak2012influences}. We choose family education as the research context for three reasons. First, it is a representative setting for deliberate decision making \cite{anderson2007parent}, in which parents must work through conflicting values rather than identify a single correct answer. Second, education occupies a particularly central place in many Chinese families \cite{hong2015capital}, making such both routine and high stakes. Third, these decisions often unfold over time, requiring parents to revisit considerations, compare perspectives, and gradually form a rationale they can accept \cite{adshead2008educational}.


\section{Formative Study}
\label{sec:FormativeStudy}
To understand how people make decisions in everyday life and how conversational LLMs are used when exploring such decisions, we conducted a formative interview study with parents who regularly make decisions within their families.

\subsection{Participants and Procedure}
We recruited 11 parents through Xiaohongshu, a social media platform in China~\cite{xiaohongshu_platform}. All participants had experience making complex decisions about their children’s education. During screening, prospective participants provided demographic information and reported how often they made decisions in their families. In the final sample, three parents reported making family decisions about once a day, three about once every three days, three about once a week, and two about once a month. Their children ranged in age from 4 to 18, spanning kindergarten through high school, allowing us to capture decision-making across contexts such as school choice, academic pressure, extracurricular planning, and family communication about learning. Participants were 30-50 years old (\(M = 39.5\)), including 8 women and 3 men.

The study lasted about 20 minutes per participant. Participants first described a deliberate education-related decision regarding their child, focusing on the decision context, competing considerations, and the final decision-making process. They then spent about 10 minutes discussing a similar education-related decision that involved weighing competing considerations with Doubao, a widely used conversational LLM in China, and shared the chat transcript with us. We audio-recorded and transcribed all sessions, and conducted thematic analysis \cite{braun2012thematic} of the interview transcripts and chat records to identify recurring patterns in how participants used LLMs to deliberate and engage with differing viewpoints.

\subsection{Findings}
Our analysis of participants’ decision narratives and LLM chat transcripts revealed a mismatch between the demands they associated with deliberate decision making and the interactional affordances of conversational LLMs. While participants appreciated the speed and responsiveness of the model, they also described recurring difficulties in surfacing conflict, maintaining an active evaluative role, and comparing considerations across turns.

\subsubsection{C1: Deliberate decision maker needed more explicit support for engaging with conflict}
In the family education scenarios described by our participants (U2, U4, U5, U8, U9), parents faced tensions between improving academic performance and protecting their child’s interests and emotional well-being, while also considering financial cost and the risk of adding further learning pressure through extracurricular tutoring.
U1 described feeling pulled between two opposing concerns, \textit{"if the child does not attend tutoring, they might fall behind"} but also \textit{"the child is already very tired, and adding more classes might be too much pressure"}. 
In other cases, conflict also emerged within the family (U7, U9, U11). Some family members argued that \textit{"since other children are attending tutoring, ours should not fall behind either"}, whereas the parent worried about the additional stress and burden that tutoring could place on the child and the family.

However, during direct interaction with conventional conversational LLMs, these tensions were rarely unpacked as distinct and inspectable viewpoints. Instead of separating competing reasons for and against tutoring, the model often collapsed them into a single recommendation (U1, U2, U5), for example by suggesting that tutoring could be helpful if parents remained mindful of the child’s stress. This made the conclusion visible, but not the conflict behind it.  As U3 noted, the system tended to \textit{"give an answer directly"} rather than helping them examine competing considerations first. Several participants (U4, U5, U8) likewise preferred the system to first show \textit{"different possible ways of thinking"} or \textit{"different angles to consider"} before suggesting what to do.

\subsubsection{C2: Conversational LLM interaction tends to shift deliberation toward answer-seeking and recommendation}
Deliberate decision makers typically need to maintain an active evaluative role, gradually forming their own judgment by comparing alternatives and clarifying what matters most to them. 
However, parents often turned to conversational LLMs for answers rather than for help unpacking different options. This tendency was reflected in how they framed their questions.
Many participants (U3, U4, U6, U9, U10, U11) directly framed their questions as "What should I do?" or "Do you think this would be appropriate?" For example, U5 asked the model, \textit{"Do you think I should call a family meeting and discuss this formally?"} Rather than inviting the model to help compare different courses of action, such questions positioned the model as a judge or recommendation provider. Parents’ interview responses reinforced this pattern. For instance, U11 explained that they were mainly "curious about what it would recommend."

At the same time, the model’s response style further reinforced this answer-seeking pattern. Participants (U1, U9) reported that LLMs often moved quickly from problem description to recommendation, presenting a seemingly clear and reasonable course of action rather than first helping them unpack alternatives, compare key considerations, or clarify uncertainty. U1 noted that the model would "very quickly tell you what to do". U9 described that before they had fully thought through the differences between possible options, the model had already begun suggesting a solution.

\subsubsection{C3: Linear chat makes cumulative comparison and integration difficult}
Deliberate decision making often unfolds cumulatively, requiring users to revisit, compare, and integrate reasons and viewpoints across turns. However, several participants (U2, U7, U8, U11) described that as the conversation lengthened, earlier considerations became harder to keep in view. U3 noted that once the chat became longer, they could no longer clearly remember the reasons discussed earlier, and U7 explained that they had to repeatedly scroll back to reconstruct how different points related to one another. These accounts suggest that while linear chat supports sequential question answering, it is poorly suited to the cumulative comparison and integration required in deliberate decision making.

\section{Design Goal}
\label{sec:Desgingoal}
In the formative study, conversational responses sometimes combined competing reasons into a single recommendation (C1) or offered advice before parents had finished comparing their options (C2). As conversations grew longer, parents also described difficulty revisiting earlier reasons (C3). These observations motivated three design goals for helping users inspect competing viewpoints, form their own judgments, and revisit arguments across turns. Cognitive conflict theory informs the first goal by suggesting that encountering competing viewpoints can prompt people to reconsider their judgments~\cite{braasch2020role,baron1991positive}.

\textbf{DG1: Externalize conflicting perspectives as distinct and inspectable viewpoints.}
To address C1, the system should avoid collapsing competing considerations into a single synthesized recommendation. Instead, it should surface conflicting perspectives as explicit, separable viewpoints so that users can examine why different positions conflict before moving toward a conclusion.

\textbf{DG2: Keep users in an active evaluative role rather than steering them toward answer-seeking.}
To address C2, the system should discourage interaction patterns in which the model acts as a judge or recommendation provider too early. Instead, it should support users in comparing alternatives, clarifying trade-offs, and gradually forming their own judgment through human-in-the-loop evaluation and steering.

\textbf{DG3: Provide a persistent structure for cumulative comparison and integration over time.}
To address C3, the system should organize arguments in a persistent external structure that remains visible across turns. This structure should help users revisit earlier considerations, compare competing viewpoints side by side, and integrate them into a coherent rationale over the course of deliberation.

Table~\ref{tab:formative-design-mapping} links each formative challenge to a design goal and its implementation in DtDTree.

\begin{table*}[t]
  \caption{Mapping formative findings to design goals and DtDTree features.}
  \label{tab:formative-design-mapping}
  \Description{Three rows connect formative challenges to design goals and implemented features. The features make conflicting arguments visible, let users guide expansion through feedback, and retain arguments for comparison across turns.}
  \begingroup
  \begin{tabular}{@{}p{.34\linewidth}p{.23\linewidth}p{\dimexpr.43\linewidth-4\tabcolsep\relax}@{}}
    \toprule
    \textbf{Formative finding} & \textbf{Design goal} & \textbf{DtDTree implementation} \\
    \midrule
    \textbf{Challenge C1.} The chatbot often combined competing reasons into a single recommendation. &
    \textbf{DG1.} Make conflicting perspectives separately inspectable. &
    Argument nodes appear under their pro or con stance. Opposition edges link arguments that express conflicting considerations. \\
    \addlinespace
    \textbf{Challenge C2.} Participants described receiving advice before they had compared their options. &
    \textbf{DG2.} Let users evaluate arguments and guide further exploration. &
    Users give feedback on individual argument nodes. Selecting \textit{Next Round} uses that feedback to guide one round of expansion. \\
    \addlinespace
    \textbf{Challenge C3.} Participants described scrolling back to reconstruct how points across turns related to one another. &
    \textbf{DG3.} Keep earlier arguments available for comparison across turns. &
    The system adds new arguments and links to the existing tree, preserving earlier arguments for review. \\
    \bottomrule
  \end{tabular}
  \endgroup
\end{table*}


\section{Structuring Conflicts Into Decisions Trees}
To realize these design goals, we adopt debate as the core interaction structure. Debate allows the system to externalize conflict as competing viewpoints rather than collapsing them into a single recommendation (DG1), keeps users in an evaluative role by asking them to inspect and respond to opposing arguments instead of receiving an immediate answer (DG2), and produces an evolving set of claims that can be accumulated into a persistent structure for comparison over time (DG3). Based on this rationale, our system organizes deliberation as a Debate-to-Decision Tree (DtDTree), which incrementally transforms debate interactions into an inspectable representation for decision support. Although we refer to the representation as a tree, it is more precisely a decision-oriented debate graph with a hierarchical backbone that organizes the decision question, opposing stances, and argument units into levels while also preserving cross-links among related arguments.

\subsection{DtDTree Representation}

We represent deliberation as a structured debate tree \(T = (V, E_h, E_o)\), where \(V\) is the set of nodes, \(E_h\) is the set of hierarchical edges, and \(E_o\) is the set of opposition edges.
The distinction among question, stance, and argument nodes parallels the distinction among issues, positions, and arguments in gIBIS~\cite{conklin1988gibiscscw}.

A stance node represents a position on the decision question, such as pro or con. Table~\ref{tab:dtdtree-roles} defines the three node types and two edge types.

\begin{table*}[t]
  \caption{Node and edge roles in DtDTree.}
  \label{tab:dtdtree-roles}
  \Description{The table defines three node types and two edge types. Hierarchical edges connect the question to stances and stances to arguments. Opposition edges connect conflicting arguments across stances.}
  \begingroup
  \begin{tabular}{@{}p{.30\linewidth}p{\dimexpr.70\linewidth-2\tabcolsep\relax}@{}}
    \toprule
    \textbf{Element} & \textbf{Role} \\
    \midrule
    Question node \(q \in V_q\) & Represents the user's decision question. \\
    Stance node \(s \in V_s\) & Represents a position on the question, such as pro or con. \\
    Argument node \(a \in V_a\) & Records a claim and its supporting rationale under a stance. \\
    Hierarchical edge \(E_h\) & Connects the question to a stance or a stance to one of its arguments. \\
    Opposition edge \(E_o\) & Links two arguments from opposing stances that express conflicting considerations. \\
    \bottomrule
  \end{tabular}
  \endgroup
\end{table*}

Nodes are partitioned into three types:
\begin{equation*}
V = V_q \cup V_s \cup V_a
\end{equation*}
where \(V_q\) denotes the set of question nodes, \(V_s\) denotes the set of stance nodes, and \(V_a\) denotes the set of argument nodes.

A question node \(q \in V_q\) represents the focal decision problem. Each question node is connected to stance nodes \(s \in V_s\), which capture the major opposing positions in the debate, such as \(\mathrm{pro}\) and \(\mathrm{con}\). Under each stance node, the system organizes argument nodes \(a \in V_a\), where each argument node represents a decision-relevant consideration expressed as a claim together with its supporting rationale. Each argument node is associated with a stance assignment
\begin{equation*}
\sigma(a) \in \mathcal{S} = \{\mathrm{pro}, \mathrm{con}\},
\end{equation*}
indicating whether the argument belongs to the supporting or opposing side of the debate.

We use two types of edges. Hierarchical edges
\begin{equation*}
E_h \subseteq (V_q \times V_s) \cup (V_s \times V_a)
\end{equation*}
define the main structure of the debate by connecting the focal question to stance nodes and stance nodes to their associated arguments. Opposition edges
\begin{equation*}
E_o \subseteq V_a \times V_a
\end{equation*}
connect argument nodes that express conflicting considerations across the debate. Together, these two edge types preserve both the overall organization of the debate and the key conflicts that users need to inspect during deliberation.
DtDTree uses opposition edges to mark a single type of cross-branch relation, linking arguments from opposing stances that express conflicting considerations.

Argument nodes are interactive and can be evaluated by users. For each argument node \(a \in V_a\), the user may assign a feedback label
\begin{equation*}
y(a) \in \mathcal{Y} = \{\mathrm{agree}, \mathrm{disagree}, \mathrm{unsure}, \mathrm{clear}\}.
\end{equation*}
Here, \(\mathrm{agree}\) indicates that the user accepts the argument, \(\mathrm{disagree}\) indicates rejection, \(\mathrm{unsure}\) indicates uncertainty or partial endorsement, and \(\mathrm{clear}\) indicates that the user chooses not to evaluate the argument. These labels serve as explicit human feedback signals for subsequent recommendation and tree-update procedures.

\subsection{DtDTree Construction}
DtDTree prioritizes breadth early in deliberation so that users can compare competing considerations before deciding which ones to examine in depth. The tree presents arguments for opposing stances in parallel branches, allowing users to inspect several considerations side by side. After identifying a consideration they want to explore further, users can give feedback on the corresponding argument to guide subsequent expansion.

The system constructs the DtDTree through an iterative pipeline involving two LLM-based components and one persistent structural state. Let \(T^{(t)}\) denote the tree state after round \(t\), with \(T^{(0)}\) initialized from the user question and its associated stance nodes.

At each round \(t\), the \textit{DebateAgent} takes the focal question together with the current tree state and generates stance-specific debate text:
\begin{equation*}
D^{(t)} = \mathrm{DebateAgent}(q, T^{(t-1)}, P^{(t-1)}),
\end{equation*}
where \(D^{(t)}\) denotes the generated debate content for the current round, and \(P^{(t-1)}\) denotes the current user preference state when available.

The \textit{ModeratorAgent} then transforms the generated debate text into updates to the DtDTree. Given the current debate output and the existing tree state, it identifies argument units, assigns each unit to a stance, and inserts the resulting nodes into the question--stance--argument hierarchy through hierarchical edges. It also adds opposition edges between arguments when they express conflicting considerations across stances. Formally, the tree state is updated as
\begin{equation*}
T^{(t)} = \mathrm{ModeratorAgent}(T^{(t-1)}, D^{(t)}).
\end{equation*}

Rather than rebuilding the structure from scratch after each round, the system updates \(T^{(t)}\) incrementally, allowing the DtDTree to grow together with the debate while preserving continuity over time. In this way, the \textit{DebateAgent} expands the decision space, while the \textit{ModeratorAgent} converts free-form debate text into a persistent and structured representation that can be inspected and extended across rounds.
Algorithm~\ref{alg:dtdtree-construction} in \ref{app:dtdtree-pseudocode} details how the two agents update the tree and how feedback on individual arguments guides subsequent expansion.

\subsection{Human-in-the-Loop Steering}

Although the DtDTree is generated incrementally, users remain actively involved in shaping the deliberation. Each argument node in the graph is clickable. Selecting a node reveals the corresponding argument content, including the claim and its supporting rationale, in a detail panel. Users can then assign one of four feedback labels to the node:
\[
y(a) \in \mathcal{Y} = \{\mathrm{agree}, \mathrm{disagree}, \mathrm{unsure}, \mathrm{clear}\}.
\]

Let \(P^{(t)}\) denote the set of feedback labels assigned by the user in round \(t\):
\begin{equation*}
P^{(t)} = \{(a_i, y(a_i))\}_{i=1}^{m_t},
\end{equation*}
where \(m_t\) is the number of argument nodes evaluated in that round. Unlike the persistent tree state, \(P^{(t)}\) is local to the current interaction round and serves as a temporary steering signal.

For each argument node \(a\) evaluated in round \(t\), the system applies a feedback-conditioned expansion policy
\[
g(y(a)) \in \{0,1,2,3\},
\]
which determines how many follow-up arguments should be generated from that node. In the current system,
\[
\begin{aligned}
g(\mathrm{disagree}) &= 0, & g(\mathrm{agree}) &= 1,\\
g(\mathrm{unsure}) &\in \{2,3\}, & g(\mathrm{clear}) &\in \{2,3\}.
\end{aligned}
\]

Intuitively, a \(\mathrm{disagree}\) label stops further expansion from that node. An \(\mathrm{agree}\) label leads the system to generate one additional supporting argument. In contrast, \(\mathrm{unsure}\) and \(\mathrm{clear}\) indicate unresolved or underexplored considerations, so the system generates two to three supplementary arguments to further elaborate that branch.

Formally, given the current tree state \(T^{(t)}\) and the round-level feedback \(P^{(t)}\), the DebateAgent generates a set of follow-up arguments
\begin{equation*}
\Delta A^{(t)} = \mathrm{DebateAgent}(T^{(t)}, P^{(t)}),
\end{equation*}
where the number of generated arguments associated with each evaluated node \(a\) is determined by \(g(y(a))\). The ModeratorAgent then converts these follow-up arguments into structural updates
\begin{equation*}
T^{(t+1)} = \mathrm{ModeratorAgent}(T^{(t)}, \Delta A^{(t)}).
\end{equation*}

In each round, users can provide feedback on individual argument nodes in the displayed tree. When they select \textit{Next Round}, the system uses the feedback collected in that round to guide a single round of expansion. The resulting changes persist in the updated tree. The feedback itself is scoped to that expansion and is not stored as a separate long-term preference state. Through this cycle, users evaluate individual arguments and decide when to continue the debate.





\section{Debate System Interface}
\begin{figure*}[t]
    \centering
    \includegraphics[width=\textwidth]{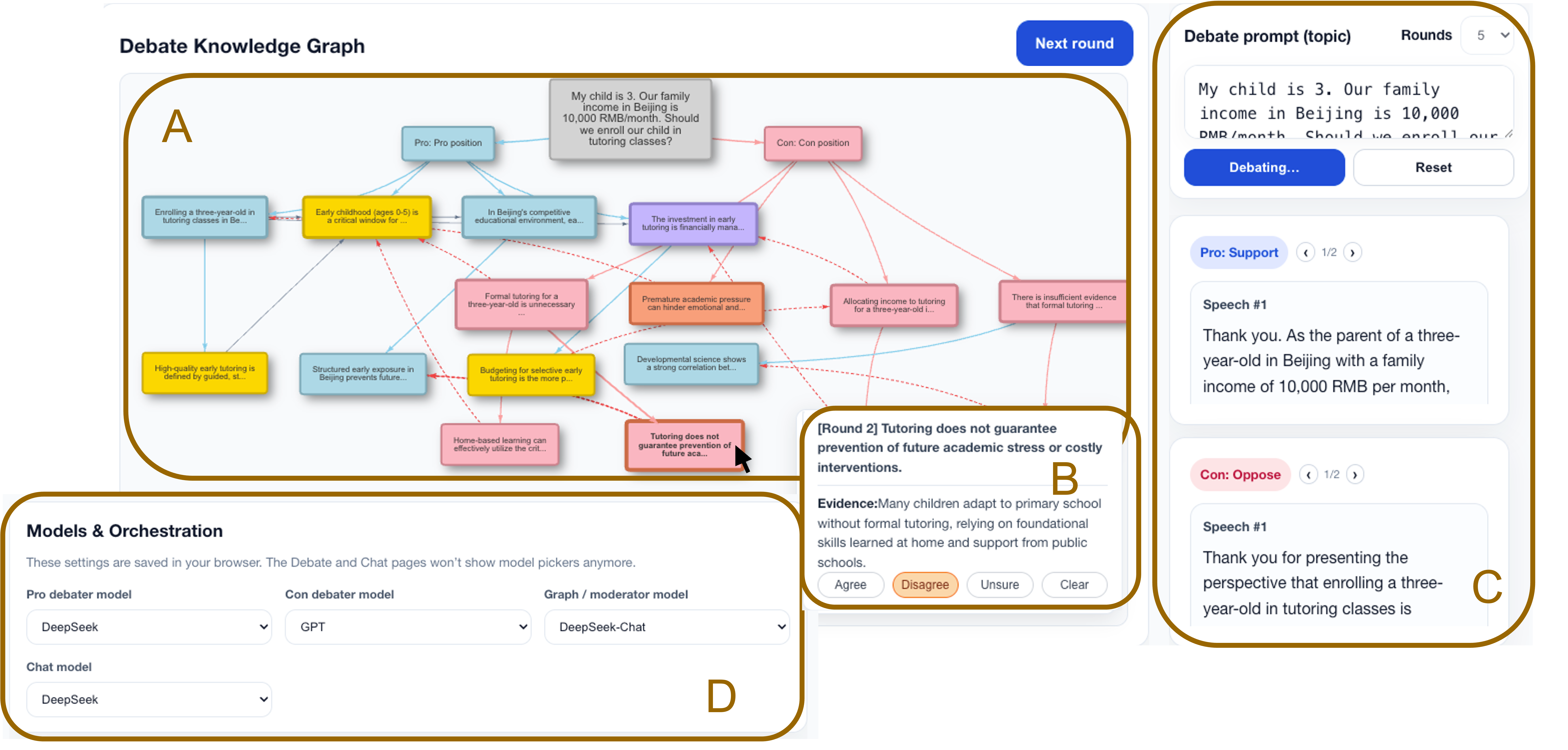}
    \caption{Interface overview of DtDTree: (A) The main debate graph visualizes the evolving DtDTree, organizing the focal question, the pro and con stances, and their associated argument nodes. Blue edges indicate the hierarchical structure of the debate, while red dashed edges indicate opposition relations across arguments. 
(B) Selecting an argument node opens a detail card showing the full claim and supporting rationale, where users can evaluate the node by marking \textit{Agree}, \textit{Disagree}, \textit{Unsure}, or \textit{Clear}. 
(C) The right panel presents the debate prompt and the sequential speeches generated for the pro and con sides, preserving the temporal flow of the debate. 
(D) The orchestration panel allows configuration of the underlying models for the pro side, con side, graph moderator, and chat assistant.}
    \Description{The graph links a decision question to opposing stances and their arguments. Solid blue lines show the hierarchy and dashed red lines link conflicting arguments. Selecting a node reveals its rationale and feedback options. Adjacent panels show the speech sequence and model assignments.}
    \label{fig:interface}
\end{figure*}

The interface (Fig.~\ref{fig:interface}) turns a user’s decision question into an inspectable and steerable debate. It presents the debate in three coordinated forms: a persistent DtDTree that organizes arguments structurally, a debate transcript panel that preserves the debate as a temporal sequence, and node-level controls that let users shape how the tree expands.

\label{sec:Interface}

\textbf{Overview and Setup.} To set up a debate, users enter a question and select the models that will generate the pro and con arguments. The system then generates alternating pro and con speeches and incrementally converts them into the DtDTree (Fig.\ref{fig:interface} A). As the debate unfolds, new arguments and their opposition relations are added to the graph, while the right panel preserves the textual trace of the exchange. The bottom panel (Fig.\ref{fig:interface} D) exposes the underlying model configuration, including the pro debater, con debater, and graph moderator.

\textbf{Coordinated views.} The interface combines multiple coordinated views to support both overview and detail. The central graph view (Fig.\ref{fig:interface} A) provides a structural overview of the debate by organizing the focal question, stance nodes, and argument nodes into the DtDTree. The debate transcript panel preserves the temporal trace of the pro and con debate, allowing users to inspect the original generated text in sequence (Fig.\ref{fig:interface} C). When a user selects a node in the graph, a detail card (Fig.\ref{fig:interface} B) reveals the full argument content, including its claim and supporting rationale, enabling local inspection without overloading the graph view. In addition, the settings panel exposes the underlying model orchestration, including the models used for the two debaters and the graph moderator.

\textbf{Node-level steering.} As shown in Figure~\ref{fig:Contrast}, DtDTree supports steering through local feedback on individual argument nodes. The top of the figure shows the default expansion pattern, in which the debate tree grows automatically into pro and con branches. The bottom shows how this growth changes once users evaluate selected nodes. Rather than expanding all branches uniformly, the system redirects subsequent generation according to node-level feedback: \textit{Agree} extends a branch, \textit{Disagree} stops it, and \textit{Unsure} prompts further elaboration. This makes the graph not only a representation of debate structure, but also a control surface for shaping how deliberation unfolds over time.


\section{User Evaluation}
\label{UserStudy}
\subsection{Study Design}
We used a within-subject comparative design to evaluate two key design elements in DtDTree, structured argument representation and debate-based conflict generation. Participants experienced three conditions, direct consultation with a conversational LLM (C1), a single-LLM version of DtDTree that organized considerations into a structured tree (C2), and the full DtDTree system, in which two LLMs generated competing perspectives through debate within the same interface (C3). Comparing C1 and C2 isolated the effect of structured argument representation, while comparing C2 and C3 examined the added value of multi-model debate for generating explicit conflict beyond structure alone. Because all participants completed all three conditions, the design reduced between-subject variability and enabled within-participant comparison across progressively richer forms of AI support.

Each participant completed three distinct decision tasks related to supplementary tutoring. Supplementary tutoring was selected because it gives parents a concrete decision in which potential academic benefits can conflict with concerns about their child's workload and well-being. This tension provided a basis for examining how the three conditions supported the comparison of competing considerations. All six possible orders of the three conditions were used to counterbalance presentation order across participants. For each participant, the three tasks were randomly assigned to the conditions, with one task per condition.

In Task A, parents decided whether to enroll their child in mathematics tutoring after a decline in grades. In Task B, they decided whether to add English tutoring to an already busy extracurricular schedule. In Task C, they decided whether to renew tutoring after a fee increase when their child wanted to continue. Table~\ref{tab:participant-session-order} in \ref{app:participant-session-order} reports the condition and task orders verified from the available session records.

\subsection{Participants and Procedure}
We recruited 24 parents from diverse family backgrounds in China. Participants ranged in age from 24 to 52 years old ($M=33.1$), including 14 fathers and 10 mothers. They represented varied educational, occupational, and regional backgrounds, providing a heterogeneous sample across urban and non-urban family contexts. Their children ranged from 3 to 17 years old and covered educational stages from kindergarten to high school. This variation allowed us to examine DtDTree across family decision contexts involving children at different developmental stages.

All study sessions were conducted remotely via video conferencing. Participants accessed the DtDTree prototype through a web interface deployed on our server and completed the study online under researcher guidance. Each study session lasted approximately 60 minutes, including a 5-minute introduction, 45 minutes of testing, and a 10-minute semi-structured interview. During the testing phase, each participant completed three decision-making sessions, one under each experimental condition. In each session, the participant used the assigned system to work through one of the three tutoring-related decision tasks, drawing on their family circumstances. After each session, participants completed a post-task questionnaire about their experience. We also collected interaction logs and qualitative feedback for further analysis.

\subsection{Measures}
\subsubsection{Scale Metrics}

The first four items in the scale (Figure~\ref{fig:scale-items} in \ref{appendix:exp}) measured perceived perspective diversity, consideration awareness, comparison support, and user agency. The remaining items were adapted from the Decisional Conflict Scale (DCS)~\cite{o1995validation} and grouped into three dimensions: \textit{Decision Uncertainty}, \textit{Factors Contributing to Uncertainty}, and \textit{Perceived Effective Decision Making}.

\subsubsection{Coding Metrics}
We analyzed the interview data using inductive thematic coding \cite{gibbs2007thematic}. Two researchers independently coded the transcripts and resolved differences through discussion to form a shared codebook. The analysis focused on recurring themes related to DtDTree’s interaction mechanisms and improvement suggestions, and the findings were reported using representative quotations and the recurrence of themes across participants.

\subsubsection{Conflict Metrics}
\label{sec:dtdtree-conflict-metrics}
To complement participants’ subjective ratings, we also analyzed the generated debate structures quantitatively. While the DtDTree representation includes opposition edges \(E_o\) as a lightweight structural relation between locally conflicting argument nodes, our technical evaluation focuses on conflict at the stance level. Specifically, we quantify how strongly the pro and con sides diverge in the considerations they emphasize.

We define the two stance-specific argument sets as
\[
A^{+}=\{a\in V_a \mid \sigma(a)=\mathrm{pro}\},
\qquad
A^{-}=\{a\in V_a \mid \sigma(a)=\mathrm{con}\}.
\]

For each argument node \(a\in V_a\), let \(\phi(a)\in\mathbb{R}^d\) denote its semantic embedding. We cluster all argument embeddings into \(K\) latent consideration clusters
\[
C_1,C_2,\dots,C_K.
\]

Based on these shared clusters, we represent the pro and con sides as two probability distributions
\[
P=(p_1,p_2,\dots,p_K),
\qquad
Q=(q_1,q_2,\dots,q_K),
\]
where \(p_k\) and \(q_k\) denote the relative mass assigned to cluster \(C_k\) by the pro and con sides, respectively. Under hard cluster assignment, these probabilities are defined as
\[
p_k=
\frac{\sum_{a\in A^{+}} w(a)\,\mathbf{1}[a\in C_k]}
{\sum_{a\in A^{+}} w(a)},
\qquad
q_k=
\frac{\sum_{a\in A^{-}} w(a)\,\mathbf{1}[a\in C_k]}
{\sum_{a\in A^{-}} w(a)},
\]
where \(w(a)\) is the weight of argument node \(a\), set to \(1\) by default.

We then define the conflict score of the debate tree as the Jensen--Shannon divergence between the two stance-specific distributions:
\[
\mathrm{Conf}(T)=\mathrm{JSD}(P,Q).
\]
Let
\[
M=\frac{1}{2}(P+Q).
\]
Then
\[
\mathrm{JSD}(P,Q)
=
\frac{1}{2}\mathrm{KL}(P\|M)
+
\frac{1}{2}\mathrm{KL}(Q\|M),
\]
where
\[
\mathrm{KL}(P\|M)=\sum_{k=1}^{K} p_k \log\frac{p_k}{m_k},
\qquad
\mathrm{KL}(Q\|M)=\sum_{k=1}^{K} q_k \log\frac{q_k}{m_k}.
\]

A higher conflict score indicates that the pro and con sides emphasize different latent considerations, suggesting stronger divergence in argument structure. A lower conflict score indicates that the two sides rely on similar consideration distributions, suggesting weaker conflict even when both sides are present.

\subsection[Quantitative Results]{Quantitative Results}

To address the research question, the questionnaire analysis examined how participants perceived the system's support for exploring competing perspectives. The ratings captured whether participants encountered distinct viewpoints, noticed considerations they might otherwise have overlooked, and could compare opposing arguments. The analysis also examined perceived control and decisional conflict. A separate exploratory analysis characterized the generated debates by measuring how much the considerations emphasized by the pro and con sides differed across model pairings.

\subsubsection{Scale}
As the questionnaire responses were measured on Likert scales and the study followed a within-subject design, we conducted Friedman tests \cite{sheldon1996use} to examine the effect of condition on participants’ responses.
Figure~\ref{fig:scale-items} in \ref{appendix:exp} shows the mean raw responses for all 20 questionnaire items across C1, C2, and C3.

The first four questionnaire items measured participants' perceptions of the system's support for perspective exploration and decision control. Q1 assessed whether the system presented substantively different viewpoints rather than repetitive information. Mean ratings were $M_{C1}=5.26$, $M_{C2}=5.22$, and $M_{C3}=6.09$, with a significant effect of condition ($\chi^2(2)=8.94, p=.011$). Q2 assessed whether the system helped participants notice considerations they might otherwise overlook. Mean ratings were $M_{C1}=4.87$, $M_{C2}=5.65$ and $M_{C3}=6.52$, again showing a significant effect of condition ($\chi^2(2)=16.62, p<.001$). Q3 assessed whether the system supported comparison across different or opposing viewpoints. Mean ratings were $M_{C1}=4.70$, $M_{C2}=5.74$ and $M_{C3}=6.35$, with a significant effect of condition ($\chi^2(2)=35.41, p<.001$). These ratings address the research question by showing that mean ratings were highest in C3 for noticing considerations they might otherwise have overlooked (Q2) and comparing opposing viewpoints (Q3). Q4 measured participants' perceived sense of control during the decision-making process. Although mean ratings were $M_{C1}=5.57$, $M_{C2}=5.96$ and $M_{C3}=6.00$, the effect of condition was not significant ($\chi^2(2)=2.78, p=.249$), providing no clear evidence of a difference in perceived decision control across conditions.

For the remaining items, we followed the three-dimensional structure of the Decisional Conflict Scale (DCS)~\cite{o1995validation} and grouped the questionnaire into \textit{Decision Uncertainty} (Q5--Q7), \textit{Factors Contributing to Uncertainty} (Q8--Q10, Q15--Q20), and \textit{Perceived Effective Decision Making} (Q11--Q14). Figure~\ref{fig:scale-items} shows the original response scores for Q5, Q6, Q10, and Q18. For the composite scores, these four items were reverse-coded before the items within each dimension were averaged.
Friedman tests revealed a significant effect of condition for \textit{Decision Uncertainty} ($\chi^2(2)=40.96, p<.001$), with mean scores of $M_{C1}=3.57$, $M_{C2}=5.28$ and $M_{C3}=5.86$. Scores on the self-reported \textit{Factors Contributing to Uncertainty} composite differed across conditions ($\chi^2(2)=21.19$, $p<.001$), with mean scores of $M_{C1}=5.11$, $M_{C2}=5.74$ and $M_{C3}=5.90$. For \textit{Perceived Effective Decision Making}, the effect of condition was marginal ($\chi^2(2)=5.79, p=.055$), with mean scores of $M_{C1}=5.49$, $M_{C2}=6.05$ and $M_{C3}=6.01$.

\subsubsection{Conflict}
Arguments for opposing stances can still emphasize many of the same considerations. To assess whether this overlap varied across model pairings, the analysis used Jensen--Shannon divergence, defined in Section~\ref{sec:dtdtree-conflict-metrics}, to compare the distributions of considerations emphasized by the pro and con sides. The prototype supports multiple model configurations. This exploratory comparison focused on DeepSeek-V3.2~\cite{deepseek2025v32} and GPT-4o~\cite{openai2024gpt4o}, two general-purpose models from different providers. It included two self-debate pairings and two cross-model pairings, with each model taking the pro side in one cross-model pairing. Table~\ref{tab:jensen} reports the divergence for each pairing.
\begin{table}[t]
\centering
\caption{Jensen--Shannon divergence between generated pro and con arguments for each model pairing.}
\Description{A two-by-two matrix reports Jensen--Shannon divergence between the generated pro and con arguments. The rows and columns each list DeepSeek and GPT. The diagonal cells show each model debating itself, and the off-diagonal cells show the two cross-model pairings.}
\begin{tabular}{l|lcc}
\toprule
\textbf{Metric} & & \textbf{DeepSeek} & \textbf{GPT} \\
\midrule
\multirow{2}{*}{Conflict}
 & \textbf{DeepSeek} & 0.0159 & 0.0268 \\
 &\textbf{GPT}   & 0.0270 & 0.0240\\
\bottomrule
\end{tabular}
\label{tab:jensen}
\end{table}

The cross-model debates showed slightly greater semantic divergence between pro and con arguments than the same-model debates, regardless of which model took the pro side. The difference was modest, with divergence values ranging from 0.0159 to 0.0270 across all four configurations. This narrow range suggests that the opposing arguments drew from a largely shared set of considerations for the tutoring scenario. Among the same-model pairings, DeepSeek--DeepSeek produced the lowest divergence (0.0159), indicating the greatest semantic overlap between the two sides. GPT--GPT produced a higher value (0.0240), indicating greater separation than in DeepSeek self-debate. The cross-model pairings yielded the two highest values, at 0.0268 for DeepSeek--GPT and 0.0270 for GPT--DeepSeek. The small difference between these two values shows that reversing the models’ roles produced little change in the measured divergence in this evaluation.
In summary, the conflict analysis addresses the research question by showing that both cross-model pairings produced greater divergence between the considerations emphasized by the pro and con sides than either same-model pairing.

\subsection[Qualitative Results]{Qualitative Results}
\label{sec:qualitative-results}
\subsubsection{System Interaction Formats and Mechanism Design}
\paragraph{\textbf{Structured Design with Independent Argument Blocks}}
Participants described the tree-based structure in C2 and C3 as intuitive because it presented each argument separately and made it easier to understand than a long passage of text. For example, Participant 10 stated: ``\textit{A single sentence definitely seems simpler and clearer than that long paragraph from C1. It’s easier to accept.}'' At the same time, participants believed that the tree-based structure helped them better understand the relationships between different arguments, particularly in complex decision-making situations. For instance, Participant 5 mentioned: ``\textit{This format helps improve the logicality of decision-making, avoiding logical jumps or confusion in the conversation.}'' Participants also noted that the tree-based structure guided them to think step by step, with each node being clear, thus effectively reducing information overload (P10).

There are some noticeable differences between C2 and C3 in terms of the quantity and complexity of the generated visual maps. Specifically, C2 produces fewer nodes, resulting in a more concise and straightforward presentation of information. In contrast, C3 generates more nodes, although the overall user experience difference between the two is not substantial. As the number of rounds and arguments increased, some participants found that the growing number of nodes made the overall tree look cluttered and harder to scan. Participant 11 mentioned: ``\textit{If you’re not used to this graph-based tree structure, it can feel a bit confusing.}'' Moreover, compared to the traditional conversational design, the tree-based structure was relatively fixed in terms of input and interaction methods, limiting flexibility (P6).

In contrast, in the C1 traditional conversational mode, participants highly valued the flexibility and responsiveness, believing that this design provided more freedom and a more efficient interactive experience. The traditional conversational design allowed users to interact with the system through multiple prompts, offering greater operational freedom. Participant 6 stated: ``\textit{I can input my own content and ask questions, which is more flexible and convenient.}'' Furthermore, most participants noted that the C1 interaction model generated responses quickly and provided the needed arguments and reasons, significantly improving decision-making efficiency. For example, Participant 7 mentioned: ``I\textit{ can quickly get the viewpoints I want, without waiting too long.}''

Participants valued C1 for its flexibility when asking follow-up questions in their own words. In C2 and C3, the tree structure helped participants read individual arguments and examine how they related to one another. C2 presented fewer nodes, while the larger trees in C3 could become harder to scan. DtDTree’s structure was therefore useful when participants wanted to inspect specific arguments and their relationships. As nodes accumulated, however, reviewing the tree as a whole became more demanding.

\paragraph{\textbf{Pro and Con Debate Mechanism}}
Regarding content generation, although a few users felt that the differences between C2 and C3 in terms of content were not significant, the majority of users believed that both provided distinct experiences. Specifically, C2 (single model for pro and con) generated viewpoints that were relatively singular, repetitive, and lacked diversity, although it was easy to understand; whereas C3 (dual models for pro and con) generated more diverse viewpoints, but due to its higher complexity, it was more difficult to comprehend. This difference suggests that the system should dynamically adjust its design based on the user’s individual needs and characteristics to achieve a more precise match and optimization.

Users generally felt that both C2 and C3's pro and con debate mode increased their confidence in making decisions, as stated by Participant 8: ``\textit{I feel more confident in my thoughts.}'' However, some users indicated that the pro and con debate mode sometimes made them feel more uncertain. As Participant 7 mentioned: ``\textit{It makes me waver more, because both sides have valid arguments.}'' Therefore, balancing the diversity of viewpoints and the cognitive load on users is a critical challenge in system design.

In terms of mechanism design, almost all participants believed that the pro and con debate mechanism in C2 and C3 broadened their cognitive boundaries. Participants commonly reported that this mechanism helped them discover perspectives they had not previously considered, promoting a more comprehensive decision-making process. For example, Participant 10 noted: ``\textit{C2 and C3 list the pros and cons, giving me more space to deliberate.}'' Moreover, C2 and C3 effectively simulated users’ inner hesitation and weighing of options, allowing users to better clarify their thoughts. Participant 17 expressed: ``\textit{The pro and con sides are like the two viewpoints in my mind, and the system directly presents them to me, which I find great.}''

In contrast, while the C1 traditional conversational design helps users quickly focus on key viewpoints and concentrate their attention (P5, P8, P11), two participants felt that it stayed too close to their initial thinking or did not bring out viewpoints they had yet to consider (P17, P22). \textbf{P17} described how the system seemed to anticipate their intent, saying, ``\textit{I feel that sometimes the system guesses what I mean and caters to me.}'' \textbf{P22} described how the conversation offered few new perspectives, noting, ``\textit{(The direct conversation) doesn’t fully show me viewpoints I haven’t considered.}'' Thus, although C1 has advantages in efficiency, it fails to effectively push users to explore broader perspectives and viewpoints.

\paragraph{\textbf{User Feedback Mechanism Design}}
In this study, the user feedback section design of both C2 and C3 is consistent, significantly enhancing users' sense of involvement and control. After the inclusion of the ``Agree/Disagree/Unsure'' feedback buttons, participants generally reported that this mechanism effectively stimulated their active thinking and helped clarify their stance on each viewpoint. Participant 19 stated: ``\textit{It effectively promotes my active thinking.}'' Additionally, C2 and C3 provided users with greater flexibility by adding a ``Clear'' feedback button, allowing users to choose whether or not to express their stance on a particular viewpoint. This flexibility gave users more personalized decision-making space, as Participant 21 said: ``\textit{I can choose whether to express my opinion on a viewpoint or not.}'' However, despite C2 and C3 providing relatively large feedback freedom, some users mentioned that the overall experience did not significantly change. This suggests that, while the system provides users with some control, the control remains relatively fixed and does not fully align with users' needs.

\begingroup\emergencystretch=1.5em
Furthermore, the design of C2 and C3 facilitated cognitive changes by providing timely feedback. After users provided their feedback, the system visually displayed their leanings through color changes and other visual elements, helping users clarify their choices and further deepen the decision-making process. As Participant 22 stated: ``\textit{The system shows me my leaning more clearly, which helps me make decisions.}''
\par\endgroup

Overall, the feedback design in C2 and C3 enhanced users' sense of involvement and decision-making freedom. Although there is room for improvement, the effective feedback mechanism promoted users’ cognitive changes and decision clarity. Future designs should focus on maintaining user control while enhancing the flexibility and personalization of the feedback mechanism.

\paragraph{\textbf{Argument Guidance Mechanism Design}}
In C2 and C3, the argument guidance mechanism, which uses dashed and solid lines to distinguish the relationships between viewpoints, was perceived by participants as an effective way to reveal the potential integration of conflicting viewpoints, providing insight. P9 noted that the dashed lines helped them see how different viewpoints related and notice considerations they had not previously thought of. However, some participants reported that they did not notice these lines during use, indicating that the visual design lacked sufficient distinguishability. Additionally, some users mentioned that ``too many lines'' affected visual clarity, with suggestions that a list format might be clearer (P10). Therefore, future designs should carefully consider the use of lines to improve both recognizability and the visual experience.

\subsubsection{System Improvement Suggestions}
\begingroup\emergencystretch=1.5em
From the feedback provided by users, several valuable suggestions for improvement emerged:
\par\endgroup

\begin{itemize}
    \item \textbf{Multidimensional Feedback Function:} Respondents suggested adding a clickable highlighting function to help users easily track the connections and nodes related to a particular viewpoint, thus improving the clarity of thought tracking and enhancing the system’s operability (P17).
    \item \textbf{Integration of Multi-turn Dialogue and Tree Structure:} Users expected the system to support multi-turn prompt input combined with a tree structure to enhance flexibility and interactivity (P6).
    \item \textbf{Decision Summary:}
    A participant suggested that the system generate a summary to help them
    review how they reached their decision and why they made it (P10).
    \item \textbf{Voice Support: }Some users recommended adding voice input functionality, particularly for a more diverse age group of users, which would significantly improve the system’s applicability and usability (P9, P21).
\end{itemize}

These suggestions provide essential references for future system optimization and offer directions for better meeting user needs and improving the experience of decision support systems.

\subsection{Output Quality and Error Analysis}
Beyond participants’ subjective perceptions, we manually analyzed the generated debate trees to assess output quality. We focused on argument validity, relation validity, and recurring issues across model outputs. Coding was conducted at the argument-node level for argument issues and at the opposition-edge level for relation issues. Two researchers jointly reviewed the session recordings and generated debate trees using a shared coding scheme.

\paragraph{Argument validity.}
All coded argument nodes were judged to be decision-relevant and consistent with their assigned stance, indicating high argument-level validity. At the same time, validity did not always imply high quality. To further characterize these quality issues, we coded generated argument nodes for recurring problems. Under this analysis in Table~\ref{tab:error}, 8.8\% of DeepSeek-generated argument nodes and 36.2\% of GPT-generated argument nodes were labeled as semantically redundant, indicating that some arguments repeated earlier points with limited novelty. In addition, 57.1\% of DeepSeek-generated argument nodes and 42.1\% of GPT-generated argument nodes were labeled as over-generalized, suggesting that these arguments relied on generic rather than decision-specific reasoning.

\paragraph{Relation validity.}
\begingroup\emergencystretch=1.5em
Most opposition edges linked arguments that reflected genuine conflict in perspective, indicating generally strong relation-level validity. At the same time, 15.7\% of DeepSeek-generated opposition edges and 12.2\% of GPT-generated opposition edges were coded as incorrect opposition links. This suggests that structural opposition in the tree did not always correspond to substantive conflict, and that some relation assignments were based on only weak or superficially contrasting claims.
\par\endgroup

\begin{table}[t]
\centering
\caption{Percentages of recurring argument- and relation-level issues in debate trees generated with DeepSeek and GPT.}
\Description{The table compares percentages for DeepSeek and GPT. Argument-level issues include semantic redundancy and over-generalized reasoning. Incorrect opposition links are reported as a relation-level issue.}
\begin{tabular}{lcc}
\toprule
\textbf{Issue Type} & \textbf{DeepSeek (\%)} & \textbf{GPT (\%)} \\
\midrule
\multicolumn{3}{l}{\textbf{Argument-level issues}} \\
Semantic redundancy & 8.8 & 36.2 \\
Over-generalized reasoning & 57.1 & 42.1 \\
\midrule
\multicolumn{3}{l}{\textbf{Relation-level issues}} \\
Incorrect opposition link & 15.7 & 12.2 \\
\bottomrule
\end{tabular}
\label{tab:error}
\end{table}

The error analysis identifies three opportunities to improve DtDTree. Semantically redundant nodes can add branches without introducing new considerations, motivating checks for whether a proposed node adds a distinct reason before it is inserted. Over-generalized arguments motivate follow-up prompts that ask how a reason applies to the user's specific decision. Incorrect opposition links pose a separate problem because users rely on these links to identify arguments worth comparing. The interface could show why two arguments were linked and let users flag links that do not reflect a substantive disagreement.

\section{DISCUSSION}
\subsection{Externalizing Conflict Supports Deliberate Decision Making}

A key implication of our findings is that conflict-centered design can strengthen individual decision making. Prior decision-making research has often emphasized collective \cite{papachristou2025leveraging} and multi-party settings \cite{zhang2023deliberating,mastrianni2025beyond}, while AI support for individual users has more often focused on advice, recommendation, and other forms of cognitive support \cite{lu2024does,sarma2025more,reicherts2025ai}. Our results connect these lines of work by showing that individual decisions also require working through competing values, constraints, and anticipated perspectives of others. In this sense, individual decision making is rarely purely individual. Externalizing such conflict helps users compare alternatives more deliberately, resist premature convergence, and remain actively involved in forming their own rationale. Because these conflicts already embed the perspectives of others, this design logic may also extend to group decision making and multi-party deliberation.

Our findings also suggest that AI support should do more than optimize answer quality. It should help users remain in deliberation before reaching closure. Existing systems often improve support by providing better recommendations, clearer explanations, or additional opinions \cite{dubiel2024hey,lu2024does,de2025cognitive}. In our formative study, participants described how conversational LLMs often moved quickly from problem description to recommendation, reinforcing answer-seeking rather than sustained comparison. DtDTree addresses this tendency by keeping competing perspectives visible and unresolved for longer, making tensions among alternatives, values, and trade-offs easier to inspect over time. This supports revisiting earlier considerations, questioning plausible conclusions, and continuing comparison before committing to a choice. Conflict-centered design therefore contributes not only more viewpoints, but also stronger conditions for reflection and ongoing rationale formation.

\subsection{Structured Graphs as Interfaces for Steering Deliberation}

Our findings suggest that structured graphs can serve not only as representations of generated arguments, but also as interfaces for steering deliberation. Prior graph-based LLM systems have shown that structured views help users inspect, navigate, and verify model-generated content \cite{jiang2023graphologue,suh2023sensecape,xie2024waitgpt}, though much of this work has focused on task-oriented domains such as code and data analysis \cite{kim2025codevoyager,freund2025flowco,kazemitabaar2024improving}. DtDTree applies these ideas to deliberation by letting users revisit a specific argument, examine the reasons that challenge it, and use feedback on that argument to guide what the system generates next.

In DtDTree, the graph functions as the main interaction surface for steering deliberation. When a later argument challenges an earlier one, users need to locate the earlier argument and examine the two together before deciding which line of reasoning to pursue. Larkin and Simon~\cite{larkin1987diagram} explain how diagrams can make information that is used together easier to locate by explicitly representing relationships that readers would otherwise have to reconstruct from text. Graphologue applies a related idea to LLM interaction by allowing users to submit follow-up prompts from selected elements of a diagram~\cite{jiang2023graphologue}. In DtDTree, opposition edges let users trace a specific disagreement across branches. Users then shape subsequent expansion by deciding which arguments to continue, stop, or explore further. This shifts the graph from a display of model output to a control surface for human--LLM deliberation. Such node-level steering matters because it lets users return to a particular point of disagreement and influence how the debate develops from there.

The qualitative findings also reveal a trade-off (Section~\ref{sec:qualitative-results}). Participants valued the tree for presenting arguments as separate nodes and making their relationships easier to inspect and compare. These benefits were most apparent when participants focused on individual arguments and the links between them. As nodes accumulated across rounds, however, some participants found the tree as a whole harder to scan. Participants also experienced tree-based interaction as slower and less flexible than direct chat, where they could ask follow-up questions in their own words. Graph-based deliberation therefore offers a different interaction balance, trading immediacy for inspectability. The tree gives users a way to revisit and compare specific opposing arguments and guide their further development. Direct chat remains useful when the next step is to ask a quick, open-ended follow-up question.

These findings suggest that node-level steering can support deliberation by letting users decide which existing arguments to explore further. Prior work on structured interfaces shows how users can navigate, revise, and verify intermediate model outputs~\cite{jiang2023graphologue,suh2023sensecape,zhang2025neurosync,shi2025dxhf}. DtDTree applies this approach to conflicting arguments. When users return to a disagreement, they can inspect the arguments connected by an opposition link and use feedback on an individual argument to guide its subsequent expansion. This gives users a way to shape how a particular disagreement develops across rounds. A direct chat input could complement node-level steering by letting users raise new questions in their own words. Future evaluations could examine how users move between raising new questions and returning to specific arguments as the debate grows.

\subsection{Limitations and Future Work}
\textbf{Task experience and carryover.} Participants completed three distinct tasks about supplementary tutoring, and condition order was counterbalanced across all six possible sequences. Because the tasks shared a topic, participants may have carried considerations from earlier tasks into later ones. Some parents may also have considered or made similar tutoring decisions before the study. Both prior familiarity and experience accumulated during the session may have shaped which arguments participants found new or useful. Future studies could record participants' familiarity and initial positions before the session and examine how their responses change across task positions.

\textbf{Interface comparison and graph literacy.} The comparison between single-LLM chat (C1) and the full DtDTree (C3) varied both the interface and the debate configuration. The study did not include a dual-LLM chat condition, so this comparison cannot isolate the contribution of the tree interface in a dual-LLM setting. The study also did not systematically assess graph or data literacy, leaving open whether differences in perceived readability or clutter were related to participants' experience interpreting node-link diagrams. Future studies could present the same dual-LLM debate through both interfaces and assess whether graph literacy shapes how users locate and compare opposing arguments as debates grow.

\textbf{Transfer across domains and model configurations.} Family education offered a setting in which parents weigh competing considerations in recurring decisions. Other contexts, such as health, finance, and career planning, may differ in the expertise they require, the consequences of error, and who is accountable for decisions. Transfer may also depend on the underlying models. Changes in language, domain, or model configuration may affect the specificity and diversity of the generated arguments and the strength of the disagreements they express. Evaluations in other settings should therefore consider both the demands of the decision and the quality of the debate generated for that setting.

\textbf{Support for deeper exploration.} DtDTree prioritizes breadth early in deliberation so that users can compare competing considerations before selecting one to explore. Future work could examine how the interface can then help users investigate a selected branch in greater depth, for example by inspecting the evidence behind an argument, testing its assumptions, or tracing the consequences of an option.

\section{CONCLUSION}
\label{Conclusion}
Deliberate decision making often requires working through conflicting perspectives rather than retrieving a single correct answer. In this paper, we identified a key limitation of current conversational LLM decision support. Although such systems can provide useful advice, they offer limited support for surfacing conflict, comparing arguments over time, and keeping users actively involved in forming their own rationale. To address this gap, we presented DtDTree, a human-in-the-loop framework that combines structured debate between two LLMs with an interactive debate tree that externalizes competing perspectives and supports node-level steering. In a within-subject comparative study with 24 parents across three conditions, we found that DtDTree supported broader perspective exploration, clearer comparison of opposing viewpoints, and a more deliberate decision-making process than direct conversational interaction. Together, these findings suggest that future LLM decision-support systems should move beyond answer delivery toward interfaces that help users inspect, compare, and work through conflict over time.

\begin{acks}
This work was supported in part by the National Key Research and Development Program of China under Grant 2024YFC3307602, the Guangzhou Municipal Nansha District Science and Technology Bureau under Contract No.~2022ZD01, and the Guangdong Provincial Talent Program, Grant No.~2023JC10X009. This research is supported by Tianjin Science and Technology Plan Project under Grant 25ZXSFSN00150.
\end{acks}

\section*{AI Use Disclosure}
The authors would like to acknowledge the use of the generative AI tool in this work. Specifically, GPT-4o by OpenAI was utilized to: (1) assist in language refinement, including grammar and style corrections of existing manuscript text, and (2) generate LaTeX tables from the analyzed data results. All interpretations, conclusions, and final content remain the responsibility of the authors.

\newpage
\bibliographystyle{ACM-Reference-Format}
\bibliography{01_Debates}

@article{eriksen2018getting,
  title={Getting to agreement: Mechanisms of deliberative decision-making},
  author={Eriksen, Erik O},
  journal={International Theory},
  volume={10},
  number={3},
  pages={374--408},
  year={2018},
  publisher={Cambridge University Press}
}

@article{glockner2008modeling,
  title={Modeling option and strategy choices with connectionist networks: Towards an integrative model of automatic and deliberate decision making},
  author={Gl{\"o}ckner, Andreas and Betsch, Tilmann},
  journal={Judgment and Decision making},
  volume={3},
  number={3},
  pages={215--228},
  year={2008},
  publisher={Cambridge University Press}
}

@article{schweiger1989experiential,
  title={Experiential effects of dialectical inquiry, devil's advocacy and consensus approaches to strategic decision making},
  author={Schweiger, David M and Sandberg, William R and Rechner, Paula L},
  journal={Academy of Management journal},
  volume={32},
  number={4},
  pages={745--772},
  year={1989},
  publisher={Academy of Management Briarcliff Manor, NY 10510}
}

@article{pachur2015domain,
  title={Domain-specific preferences for intuition and deliberation in decision making},
  author={Pachur, Thorsten and Spaar, Melanie},
  journal={Journal of Applied Research in Memory and Cognition},
  volume={4},
  number={3},
  pages={303--311},
  year={2015},
  publisher={Elsevier}
}

@article{betsch200914,
  title={14 Measuring individual differences in intuitive and deliberate decision-making styles},
  author={Betsch, Cornelia and Iannello, Paola},
  journal={Foundations for tracing intuition: Challenges and methods},
  pages={251},
  year={2009},
  publisher={Psychology Press}
}

@article{mastrianni2025beyond,
  title={Beyond Decision Making: Considering Collaboration and Agency in the Design of AI-Based Decision-Support Systems for Fast-Response Medical Teams},
  author={Mastrianni, Angela and Kmetz-Cutrone, Paige and Chang, Kathryn and Stein, Jonathan Y and Sarcevic, Aleksandra},
  journal={Proceedings of the ACM on human-computer interaction},
  volume={9},
  number={7},
  pages={1--28},
  year={2025},
  publisher={ACM New York, NY, USA}
}

@article{draaisma2021impact,
  title={Impact of deliberate practice on evidence-based medicine attitudes and behaviours of health care professionals},
  author={Draaisma, Eelco and Maggio, Lauren A and Bekhof, Jolita and Jaarsma, A Debbie C and Brand, Paul LP},
  journal={Perspectives on Medical Education},
  volume={10},
  number={2},
  pages={118--124},
  year={2021},
  publisher={Springer}
}

@inproceedings{yang2023harnessing,
  title={Harnessing biomedical literature to calibrate clinicians’ trust in AI decision support systems},
  author={Yang, Qian and Hao, Yuexing and Quan, Kexin and Yang, Stephen and Zhao, Yiran and Kuleshov, Volodymyr and Wang, Fei},
  booktitle={Proceedings of the 2023 CHI Conference on Human Factors in Computing Systems},
  pages={1--14},
  year={2023}
}

@article{cook2016australian,
  title={Australian individual decision styles, intuitive and rational decision making in business},
  author={Cook, Christopher and Gonzales, Hugo},
  journal={International Proceeding of Economics Development and Research},
  volume={86},
  pages={93--100},
  year={2016},
  publisher={IACSIT Press}
}

@article{giraud2021sparring,
  title={SPARRING: A deliberate practice pedagogy for business education},
  author={Giraud-Carrier, Fran{\c{c}}ois C and Fawcett, Stanley E and Fawcett, Amydee M},
  journal={Decision Sciences Journal of Innovative Education},
  volume={19},
  number={4},
  pages={229--240},
  year={2021},
  publisher={Wiley Online Library}
}

@article{green2021algorithmic,
  title={Algorithmic risk assessments can alter human decision-making processes in high-stakes government contexts},
  author={Green, Ben and Chen, Yiling},
  journal={Proceedings of the ACM on Human-Computer Interaction},
  volume={5},
  number={CSCW2},
  pages={1--33},
  year={2021},
  publisher={ACM New York, NY, USA}
}

@article{li2025metaagents,
  title={Metaagents: large language model based agents for decision-making on teaming},
  author={Li, Yuan and Sun, Lichao and Zhang, Yixuan},
  journal={Proceedings of the ACM on Human-Computer Interaction},
  volume={9},
  number={2},
  pages={1--27},
  year={2025},
  publisher={ACM New York, NY, USA}
}

@inproceedings{10.1145/3544549.3583835,
author = {Hu, Chujin and Chong, Clarissa and Kang, Yihan and Li, Yiran and Chen, Yujie},
title = {Financial Decision Buddy: A Decision-support Tool to Bridge the Gaps in Financial Education},
year = {2023},
isbn = {9781450394222},
publisher = {Association for Computing Machinery},
address = {New York, NY, USA},
url = {https://doi.org/10.1145/3544549.3583835},
doi = {10.1145/3544549.3583835},
booktitle = {Extended Abstracts of the 2023 CHI Conference on Human Factors in Computing Systems},
articleno = {582},
numpages = {5},
location = {Hamburg, Germany},
series = {CHI EA '23}
}

@article{eigner2024determinants,
  title={Determinants of llm-assisted decision-making},
  author={Eigner, Eva and H{\"a}ndler, Thorsten},
  journal={arXiv preprint arXiv:2402.17385},
  year={2024}
}

@inproceedings{chiang2024enhancing,
  title={Enhancing ai-assisted group decision making through llm-powered devil's advocate},
  author={Chiang, Chun-Wei and Lu, Zhuoran and Li, Zhuoyan and Yin, Ming},
  booktitle={Proceedings of the 29th International Conference on Intelligent User Interfaces},
  pages={103--119},
  year={2024}
}

@article{o1995validation,
  title={Validation of a decisional conflict scale},
  author={O'Connor, Annette M},
  journal={Medical decision making},
  volume={15},
  number={1},
  pages={25--30},
  year={1995},
  publisher={Sage Publications Sage CA: Thousand Oaks, CA}
}

@article{braun2012thematic,
  title={Thematic analysis. American psychological association},
  author={Braun, Virginia and Clarke, Victoria},
  year={2012}
}

@inproceedings{chun2025conflictlens,
  title={Conflictlens: Llm-based conflict resolution training in romantic relationship},
  author={Chun, Jiwon and Zhang, Gefei and Xia, Meng},
  booktitle={Adjunct Proceedings of the 38th Annual ACM Symposium on User Interface Software and Technology},
  pages={1--3},
  year={2025}
}

@inproceedings{shaikh2024rehearsal,
  title={Rehearsal: Simulating conflict to teach conflict resolution},
  author={Shaikh, Omar and Chai, Valentino Emil and Gelfand, Michele and Yang, Diyi and Bernstein, Michael S},
  booktitle={Proceedings of the 2024 CHI Conference on Human Factors in Computing Systems},
  pages={1--20},
  year={2024}
}

@inproceedings{cai2023understanding,
  title={Understanding moderators’ conflict and conflict management strategies with streamers in live streaming communities},
  author={Cai, Jie and Wohn, Donghee Yvette},
  booktitle={Proceedings of the 2023 CHI Conference on Human Factors in Computing Systems},
  pages={1--12},
  year={2023}
}

@article{da2024automated,
  title={Automated, LLM enabled extraction of synthesis details for reticular materials from scientific literature},
  author={da Silva, Viviane Torres and Rademaker, Alexandre and Lionti, Krystelle and Giro, Ronaldo and Lima, Geisa and Fiorini, Sandro and Archanjo, Marcelo and Carvalho, Breno W and Neumann, Rodrigo and Souza, Anaximandro and others},
  journal={arXiv preprint arXiv:2411.03484},
  year={2024}
}

@article{zhou2025llm,
  title={LLM-enabled multi-modal data synthesis via cross-domain collaboration},
  author={Zhou, Xiaomao and Hu, Yujiao and Jia, Qingmin and Xie, Renchao},
  journal={IEEE Communications Magazine},
  year={2025},
  publisher={IEEE}
}

@article{park2025thinking,
  title={Thinking with Many Minds: Using Large Language Models for Multi-Perspective Problem-Solving},
  author={Park, Sanghyun and Maciejovsky, Boris and Puranam, Phanish},
  journal={arXiv preprint arXiv:2501.02348},
  year={2025}
}

@article{zhang2025ambiguity,
  title={From ambiguity to verdict: A Semiotic-Grounded Multi-Perspective agent for LLM logical reasoning},
  author={Zhang, Yunyao and Zhang, Xinglang and Sheng, Junxi and Li, Wenbing and Yu, Junqing and Chen, Yi-Ping Phoebe and Yang, Wei and Song, Zikai},
  journal={arXiv preprint arXiv:2509.24765},
  year={2025}
}

@inproceedings{liu2025personaflow,
  title={Personaflow: Designing llm-simulated expert perspectives for enhanced research ideation},
  author={Liu, Yiren and Sharma, Pranav and Oswal, Mehul and Xia, Haijun and Huang, Yun},
  booktitle={Proceedings of the 2025 ACM Designing Interactive Systems Conference},
  pages={506--534},
  year={2025}
}

@inproceedings{cheng2025oak,
  title={Oak Story: Improving Learner Outcomes with LLM-Mediated Interactive Narratives},
  author={Cheng, Alan Y and Zou, Carolyn Q and Xie, Anthony and Hsu, Matthew and Yan, Felicia and Huang, Felicity and Zhang, David K and Sharma, Arjun and Poole, Rashon and Wan Rosli, Daniel and others},
  booktitle={Proceedings of the 38th Annual ACM Symposium on User Interface Software and Technology},
  pages={1--17},
  year={2025}
}

@inproceedings{aodeng2025asktable,
  title={AskTable: LLM-Powered Interactive Visual Data Story Construction from Tables},
  author={Aodeng, Gerile and Liang, Chenwei and Zhang, Shaokun and Feng, Yunshan and Chen, Qiyang and Li, Guozheng and Liu, Chi Harold},
  booktitle={Adjunct Proceedings of the 38th Annual ACM Symposium on User Interface Software and Technology},
  pages={1--3},
  year={2025}
}

@inproceedings{aodeng2025inreactable,
  title={InReAcTable: LLM-powered Interactive Visual Data Story Construction from Tabular Data},
  author={Aodeng, Gerile and Li, Guozheng and Feng, Yunshan and Chen, Qiyang and Zhang, Yu and Liu, Chi Harold},
  booktitle={Proceedings of the 38th Annual ACM Symposium on User Interface Software and Technology},
  pages={1--16},
  year={2025}
}

@inproceedings{labruna2025retrieve,
  title={When to retrieve: Teaching llms to utilize information retrieval effectively},
  author={Labruna, Tiziano and Campos, Jon Ander and Azkune, Gorka},
  booktitle={Proceedings of the 15th International Conference on Recent Advances in Natural Language Processing-Natural Language Processing in the Generative AI Era},
  pages={623--632},
  year={2025}
}

@article{peng2023embedding,
  title={Embedding-based retrieval with llm for effective agriculture information extracting from unstructured data},
  author={Peng, Ruoling and Liu, Kang and Yang, Po and Yuan, Zhipeng and Li, Shunbao},
  journal={arXiv preprint arXiv:2308.03107},
  year={2023}
}

@inproceedings{schneiders2025objection,
  title={Objection overruled! lay people can distinguish large language models from lawyers, but still favour advice from an llm},
  author={Schneiders, Eike and Seabrooke, Tina and Krook, Joshua and Hyde, Richard and Leesakul, Natalie and Clos, Jeremie and Fischer, Joel E},
  booktitle={Proceedings of the 2025 CHI Conference on Human Factors in Computing Systems},
  pages={1--14},
  year={2025}
}

@inproceedings{awasthi2025resumegenai,
  title={ResumeGenAI: Supporting Job Seekers with LLM-Driven Resume Feedback},
  author={Awasthi, Dhruv and Rao, Pooja SB and Jayagopi, Dinesh Babu},
  booktitle={Proceedings of the 7th ACM Conference on Conversational User Interfaces},
  pages={1--9},
  year={2025}
}

@article{wester2024exploring,
  title={Exploring people's perceptions of LLM-generated advice},
  author={Wester, Joel and De Jong, Sander and Pohl, Henning and Van Berkel, Niels},
  journal={Computers in Human Behavior: Artificial Humans},
  volume={2},
  number={2},
  pages={100072},
  year={2024},
  publisher={Elsevier}
}

@article{kim2024not,
  title={Not All Options Are Created Equal: Textual Option Weighting for Token-Efficient LLM-Based Knowledge Tracing},
  author={Kim, Jongwoo and Chu, SeongYeub and Wong, Bryan and Yi, Mun Young},
  journal={arXiv preprint arXiv:2410.12872},
  year={2024}
}

@article{nair2025flow,
  title={Flow-of-Options: Diversified and Improved LLM Reasoning by Thinking Through Options},
  author={Nair, Lakshmi and Trase, Ian and Kim, Mark},
  journal={arXiv preprint arXiv:2502.12929},
  year={2025}
}

@article{seo2026assumptions,
  title={From Assumptions to Actions: Turning LLM Reasoning into Uncertainty-Aware Planning for Embodied Agents},
  author={Seo, SeungWon and Lim, SooBin and Noh, SeongRae and Kim, Haneul and Kang, HyeongYeop},
  journal={arXiv preprint arXiv:2602.04326},
  year={2026}
}

@article{parayitam2011too,
  title={Is too much cognitive conflict in strategic decision-making teams too bad?},
  author={Parayitam, Satyanarayana and Dooley, Robert S},
  journal={International Journal of Conflict Management},
  volume={22},
  number={4},
  pages={342--357},
  year={2011},
  publisher={Emerald Group Publishing Limited}
}

@article{paul2004collective,
  title={Collective memory support and cognitive-conflict group decision-making: An experimental investigation},
  author={Paul, Souren and Haseman, William D and Ramamurthy, Keshavamurthy},
  journal={Decision Support Systems},
  volume={36},
  number={3},
  pages={261--281},
  year={2004},
  publisher={Elsevier}
}

@article{woods2012using,
  title={Using cognitive conflict to promote the use of dialectical learning for strategic decision-makers},
  author={Woods, Jeffrey G},
  journal={The Learning Organization},
  volume={19},
  number={2},
  pages={134--147},
  year={2012},
  publisher={Emerald Group Publishing Limited}
}

@incollection{braasch2020role,
  title={The role of cognitive conflict in understanding and learning from multiple perspectives},
  author={Braasch, Jason LG and Scharrer, Lisa},
  booktitle={Handbook of learning from multiple representations and perspectives},
  pages={205--222},
  year={2020},
  publisher={Routledge}
}

@article{baron1991positive,
  title={Positive effects of conflict: A cognitive perspective},
  author={Baron, Robert A},
  journal={Employee Responsibilities and Rights Journal},
  volume={4},
  number={1},
  pages={25--36},
  year={1991},
  publisher={Springer}
}

@inproceedings{10.1145/3719160.3736611,
author = {Zhu, Jianlong and Kempermann, Manon and Cannanure, Vikram Kamath and Hartland, Alexander and Navarrete, Rosa M. and Carteny, Giuseppe and Braun, Daniela and Weber, Ingmar},
title = {Learn, Explore and Reflect by Chatting: Understanding the Value of an LLM-Based Voting Advice Application Chatbot},
year = {2025},
isbn = {9798400715273},
publisher = {Association for Computing Machinery},
address = {New York, NY, USA},
url = {https://doi.org/10.1145/3719160.3736611},
doi = {10.1145/3719160.3736611},
booktitle = {Proceedings of the 7th ACM Conference on Conversational User Interfaces},
articleno = {58},
numpages = {19},
location = {
},
series = {CUI '25}
}

@inproceedings{10.1145/3706598.3713470,
author = {Schneiders, Eike and Seabrooke, Tina and Krook, Joshua and Hyde, Richard and Leesakul, Natalie and Clos, Jeremie and Fischer, Joel E},
title = {Objection Overruled! Lay People can Distinguish Large Language Models from Lawyers, but still Favour Advice from an LLM},
year = {2025},
isbn = {9798400713941},
publisher = {Association for Computing Machinery},
address = {New York, NY, USA},
url = {https://doi.org/10.1145/3706598.3713470},
doi = {10.1145/3706598.3713470},
booktitle = {Proceedings of the 2025 CHI Conference on Human Factors in Computing Systems},
articleno = {1201},
numpages = {14},
location = {
},
series = {CHI '25}
}

@inproceedings{10.1145/3719160.3737635,
author = {Liang, Minhui and Luo, Yuhan},
title = {Exploring Multi-LLM Collaboration to Power Conversational Recommender System: A Case Study of Dietary Recommendation},
year = {2025},
isbn = {9798400715273},
publisher = {Association for Computing Machinery},
address = {New York, NY, USA},
url = {https://doi.org/10.1145/3719160.3737635},
doi = {10.1145/3719160.3737635},
articleno = {2},
numpages = {6},
location = {
},
series = {CUI '25}
}

@inproceedings{10.1145/3706599.3719960,
author = {Ishii, Naoki and Higuchi, Keita},
title = {A Framework for Personalized Recommendation Based on LLMs with Constrained Combinatorial Optimization},
year = {2025},
isbn = {9798400713958},
publisher = {Association for Computing Machinery},
address = {New York, NY, USA},
url = {https://doi.org/10.1145/3706599.3719960},
doi = {10.1145/3706599.3719960},
booktitle = {Proceedings of the Extended Abstracts of the CHI Conference on Human Factors in Computing Systems},
articleno = {43},
numpages = {12},
location = {
},
series = {CHI EA '25}
}

@inproceedings{10.1145/3708359.3712074,
author = {Wang, Xinru and Yu, Mengjie and Nguyen, Hannah and Iuzzolino, Michael and Wang, Tianyi and Tang, Peiqi and Lynova, Natasha and Tran, Co and Zhang, Ting and Sendhilnathan, Naveen and Benko, Hrvoje and Xia, Haijun and Jonker, Tanya R.},
title = {Less or More: Towards Glanceable Explanations for LLM Recommendations Using Ultra-Small Devices},
year = {2025},
isbn = {9798400713064},
publisher = {Association for Computing Machinery},
address = {New York, NY, USA},
url = {https://doi.org/10.1145/3708359.3712074},
doi = {10.1145/3708359.3712074},
booktitle = {Proceedings of the 30th International Conference on Intelligent User Interfaces},
pages = {938–951},
numpages = {14},
location = {
},
series = {IUI '25}
}

@article{lu2024does,
  title={Does more advice help? the effects of second opinions in AI-assisted decision making},
  author={Lu, Zhuoran and Wang, Dakuo and Yin, Ming},
  journal={Proceedings of the ACM on Human-Computer Interaction},
  volume={8},
  number={CSCW1},
  pages={1--31},
  year={2024},
  publisher={ACM New York, NY, USA}
}

@article{cao2024designing,
  title={Designing for appropriate reliance: The roles of AI uncertainty presentation, initial user decision, and user demographics in AI-assisted decision-making},
  author={Cao, Shiye and Liu, Anqi and Huang, Chien-Ming},
  journal={Proceedings of the ACM on Human-Computer Interaction},
  volume={8},
  number={CSCW1},
  pages={1--32},
  year={2024},
  publisher={ACM New York, NY, USA}
}

@inproceedings{okoso2025expressions,
  title={Do Expressions Change Decisions? Exploring the Impact of AI's Explanation Tone on Decision-Making},
  author={Okoso, Ayano and Yang, Mingzhe and Baba, Yukino},
  booktitle={Proceedings of the 2025 CHI Conference on Human Factors in Computing Systems},
  pages={1--22},
  year={2025}
}

@article{ferguson2024explanation,
  title={The explanation that hits home: the characteristics of verbal explanations that affect human perception in subjective decision-making},
  author={Ferguson, Sharon and Aoyagui, Paula Akemi and Rizvi, Rimsha and Kim, Young-Ho and Kuzminykh, Anastasia},
  journal={Proceedings of the ACM on Human-Computer Interaction},
  volume={8},
  number={CSCW2},
  pages={1--37},
  year={2024},
  publisher={ACM New York, NY, USA}
}

@article{schroeder2024can,
  title={Can you trust llm judgments? reliability of llm-as-a-judge},
  author={Schroeder, Kayla and Wood-Doughty, Zach},
  journal={arXiv preprint arXiv:2412.12509},
  year={2024}
}

@inproceedings{pareek2025s,
  title={" It's Not the AI's Fault Because It Relies Purely on Data": How Causal Attributions of AI Decisions Shape Trust in AI Systems},
  author={Pareek, Saumya and Sch{\"o}mbs, Sarah and Velloso, Eduardo and Goncalves, Jorge},
  booktitle={Proceedings of the 2025 CHI Conference on Human Factors in Computing Systems},
  pages={1--18},
  year={2025}
}

@inproceedings{nesset2021transparency,
  title={Transparency in hri: Trust and decision making in the face of robot errors},
  author={Nesset, Birthe and Robb, David A and Lopes, Jos{\'e} and Hastie, Helen},
  booktitle={Companion of the 2021 ACM/IEEE International Conference on Human-Robot Interaction},
  pages={313--317},
  year={2021}
}

@article{dubiel2024hey,
  title={“Hey genie, you got me thinking about my menu choices!” Impact of proactive feedback on user perception and reflection in decision-making tasks},
  author={Dubiel, Mateusz and Leiva, Luis A and Bongard-Blanchy, Kerstin and Sergeeva, Anastasia},
  journal={ACM Transactions on Computer-Human Interaction},
  volume={31},
  number={5},
  pages={1--30},
  year={2024},
  publisher={ACM New York, NY}
}

@article{zhang2023deliberating,
  title={Deliberating with AI: improving decision-making for the future through participatory AI design and stakeholder deliberation},
  author={Zhang, Angie and Walker, Olympia and Nguyen, Kaci and Dai, Jiajun and Chen, Anqing and Lee, Min Kyung},
  journal={Proceedings of the ACM on Human-Computer Interaction},
  volume={7},
  number={CSCW1},
  pages={1--32},
  year={2023},
  publisher={ACM New York, NY, USA}
}

@article{papachristou2025leveraging,
  title={Leveraging large language models for collective decision-making},
  author={Papachristou, Marios and Yang, Longqi and Hsu, Chin-Chia},
  journal={Proceedings of the ACM on Human-Computer Interaction},
  volume={9},
  number={7},
  pages={1--44},
  year={2025},
  publisher={ACM New York, NY, USA}
}

@inproceedings{yurrita2025towards,
  title={Towards Effective Human Intervention in Algorithmic Decision-Making: Understanding the Effect of Decision-Makers' Configuration on Decision-Subjects' Fairness Perceptions},
  author={Yurrita, Mireia and Verma, Himanshu and Balayn, Agathe and Gadiraju, Ujwal and Pont, Sylvia C and Bozzon, Alessandro},
  booktitle={Proceedings of the 2025 CHI Conference on Human Factors in Computing Systems},
  pages={1--21},
  year={2025}
}

@inproceedings{de2025amplifying,
  title={The Amplifying Effect of Explainability in AI-assisted Decision-making in Groups},
  author={de Brito Duarte, Regina and Abreu, M{\'o}nica Costa and Campos, Joana and Paiva, Ana},
  booktitle={Proceedings of the 2025 CHI Conference on Human Factors in Computing Systems},
  pages={1--15},
  year={2025}
}

@inproceedings{reicherts2025ai,
  title={AI, help me think—but for myself: Assisting people in complex decision-making by providing different kinds of cognitive support},
  author={Reicherts, Leon and Zhang, Zelun Tony and Von Oswald, Elisabeth and Liu, Yuanting and Rogers, Yvonne and Hassib, Mariam},
  booktitle={Proceedings of the 2025 CHI Conference on Human Factors in Computing Systems},
  pages={1--19},
  year={2025}
}

@inproceedings{yokoyama2025examination,
  title={An Examination of the Effectiveness and Limitations of Online Decentralized Participation in Social Decision-Making Processes: A Comparative Study of Two local community Issues and Two Types of Decision Frameworks},
  author={Yokoyama, Miki and Akahori, Wataru and Murata, Aiko and Watanabe, Junji},
  booktitle={Proceedings of the Extended Abstracts of the CHI Conference on Human Factors in Computing Systems},
  pages={1--7},
  year={2025}
}

@article{mu2024clarifygpt,
  title = {{ClarifyGPT}: A Framework for Enhancing {LLM}-Based Code Generation via Requirements Clarification},
  author = {Mu, Fangwen and Shi, Lin and Wang, Song and Yu, Zhuohao and Zhang, Binquan and Wang, Chenxue and Liu, Shichao and Wang, Qing},
  journal = {Proceedings of the ACM on Software Engineering},
  volume = {1},
  number = {FSE},
  year = {2024},
  doi = {10.1145/3660810}
}

@inproceedings{jiang2023graphologue,
  title={Graphologue: Exploring large language model responses with interactive diagrams},
  author={Jiang, Peiling and Rayan, Jude and Dow, Steven P and Xia, Haijun},
  booktitle={Proceedings of the 36th annual ACM symposium on user interface software and technology},
  pages={1--20},
  year={2023}
}

@inproceedings{freund2025flowco,
  title={Flowco: Mixed-Initiative Authoring of Reliable End-to-End Data Analyses via Dataflow Graphs and LLMs},
  author={Freund, Stephen N and Simon, Brooke and Berger, Emery D and Jun, Eunice},
  booktitle={Proceedings of the 38th Annual ACM Symposium on User Interface Software and Technology},
  pages={1--20},
  year={2025}
}

@inproceedings{kim2025codevoyager,
  title={CodeVoyager: An Interactive Tool for Rapid Code Comprehension through LLM-Assisted Graph Navigation},
  author={Kim, Yeonjoon and Jang, Kyochul and Song, Hyungwoo and Shin, Minjeong and Suh, Bongwon},
  booktitle={Adjunct Proceedings of the 38th Annual ACM Symposium on User Interface Software and Technology},
  pages={1--3},
  year={2025}
}

@inproceedings{tian2025respark,
  title={ReSpark: Leveraging Previous Data Reports as References to Generate New Reports with LLMs},
  author={Tian, Yuan and Zhang, Chuhan and Wang, Xiaotong and Pan, Sitong and Cui, Weiwei and Zhang, Haidong and Deng, Dazhen and Wu, Yingcai},
  booktitle={Proceedings of the 38th Annual ACM Symposium on User Interface Software and Technology},
  pages={1--18},
  year={2025}
}

@inproceedings{shi2025dxhf,
  title={DxHF: Providing High-Quality Human Feedback for LLM Alignment with Interactive Decomposition},
  author={Shi, Danqing and Cheng, Furui and Weinkauf, Tino and Oulasvirta, Antti and El-Assady, Mennatallah},
  booktitle={Proceedings of the 38th Annual ACM Symposium on User Interface Software and Technology},
  pages={1--14},
  year={2025}
}

@inproceedings{ozawa2025remigraph,
  title={RemiGraph: An Interactive Memory Graph for AI-Guided Life Journaling and Reminiscence Support},
  author={Ozawa Burns, Brian and Caetano, Arthur and Zhong, Alice and H{\"o}llerer, Tobias and Sra, Misha},
  booktitle={Adjunct Proceedings of the 38th Annual ACM Symposium on User Interface Software and Technology},
  pages={1--3},
  year={2025}
}

@inproceedings{coscia2025ongoal,
  title={OnGoal: Tracking and Visualizing Conversational Goals in Multi-Turn Dialogue with Large Language Models},
  author={Coscia, Adam J and Guo, Shunan and Koh, Eunyee and Endert, Alex},
  booktitle={Proceedings of the 38th Annual ACM Symposium on User Interface Software and Technology},
  pages={1--18},
  year={2025}
}

@inproceedings{gorniak2024vizability,
  title={Vizability: Enhancing chart accessibility with llm-based conversational interaction},
  author={Gorniak, Joshua and Kim, Yoon and Wei, Donglai and Kim, Nam Wook},
  booktitle={Proceedings of the 37th Annual ACM Symposium on User Interface Software and Technology},
  pages={1--19},
  year={2024}
}

@inproceedings{zamfirescu2025beyond,
  title={Beyond code generation: Llm-supported exploration of the program design space},
  author={Zamfirescu-Pereira, JD and Jun, Eunice and Terry, Michael and Yang, Qian and Hartmann, Bjoern},
  booktitle={Proceedings of the 2025 CHI Conference on Human Factors in Computing Systems},
  pages={1--17},
  year={2025}
}

@inproceedings{zhang2025neurosync,
  title={NeuroSync: Intent-Aware Code-Based Problem Solving via Direct LLM Understanding Modification},
  author={Zhang, Wenshuo and Shen, Leixian and Xu, Shuchang and Wang, Jindu and Zhao, Jian and Qu, Huamin and Yuan, Lin-Ping},
  booktitle={Proceedings of the 38th Annual ACM Symposium on User Interface Software and Technology},
  pages={1--19},
  year={2025}
}

@inproceedings{shankar2025steering,
  title={Steering semantic data processing with docwrangler},
  author={Shankar, Shreya and Chopra, Bhavya and Hasan, Mawil and Lee, Stephen and Hartmann, Bjoern and Hellerstein, Joseph and Parameswaran, Aditya and Wu, Eugene},
  booktitle={Proceedings of the 38th Annual ACM Symposium on User Interface Software and Technology},
  pages={1--18},
  year={2025}
}

@inproceedings{chung2024patchview,
  title={Patchview: Llm-powered worldbuilding with generative dust and magnet visualization},
  author={Chung, John Joon Young and Kreminski, Max},
  booktitle={Proceedings of the 37th Annual ACM Symposium on User Interface Software and Technology},
  pages={1--19},
  year={2024}
}

@inproceedings{suh2023sensecape,
  title={Sensecape: Enabling multilevel exploration and sensemaking with large language models},
  author={Suh, Sangho and Min, Bryan and Palani, Srishti and Xia, Haijun},
  booktitle={Proceedings of the 36th annual ACM symposium on user interface software and technology},
  pages={1--18},
  year={2023}
}

@article{wen2024perception,
  title={Perception of knowledge boundary for large language models through semi-open-ended question answering},
  author={Wen, Zhihua and Tian, Zhiliang and Jian, Zexin and Huang, Zhen and Ke, Pei and Gao, Yifu and Huang, Minlie and Li, Dongsheng},
  journal={Advances in Neural Information Processing Systems},
  volume={37},
  pages={88906--88931},
  year={2024}
}

@article{zhang2025simulation,
  title={Simulation as Reality? The Effectiveness of LLM-Generated Data in Open-ended Question Assessment},
  author={Zhang, Long and Zhang, Meng and Wang, Wei Lin and Luo, Yu},
  journal={arXiv preprint arXiv:2502.06371},
  year={2025}
}

@inproceedings{xie2024waitgpt,
  title={Waitgpt: Monitoring and steering conversational llm agent in data analysis with on-the-fly code visualization},
  author={Xie, Liwenhan and Zheng, Chengbo and Xia, Haijun and Qu, Huamin and Zhu-Tian, Chen},
  booktitle={Proceedings of the 37th Annual ACM Symposium on User Interface Software and Technology},
  pages={1--14},
  year={2024}
}

@inproceedings{kazemitabaar2024improving,
  title={Improving steering and verification in AI-assisted data analysis with interactive task decomposition},
  author={Kazemitabaar, Majeed and Williams, Jack and Drosos, Ian and Grossman, Tovi and Henley, Austin Zachary and Negreanu, Carina and Sarkar, Advait},
  booktitle={Proceedings of the 37th annual ACM symposium on user interface software and technology},
  pages={1--19},
  year={2024}
}

@article{hong2015capital,
  title={From capital to habitus: class differentiation of family educational patterns in urban China},
  author={Hong, Yanbi and Zhao, Yandong},
  journal={The Journal of Chinese Sociology},
  volume={2},
  number={1},
  pages={18},
  year={2015},
  publisher={Springer}
}

@article{dornbusch1990family,
  title={Family decision making and academic performance in a diverse high school population},
  author={Dornbusch, Sanford M and Ritter, Philip L and Mont-Reynaud, Randy and Chen, Zeng-yin},
  journal={Journal of Adolescent research},
  volume={5},
  number={2},
  pages={143--160},
  year={1990},
  publisher={SAGE PUBLICATIONS, INC. 2111 W. Hillcrest Dr., Newbury Park, CA 91320}
}

@article{anderson2007parent,
  title={Parent involvement in education: Toward an understanding of parents' decision making},
  author={Anderson, Kellie J and Minke, Kathleen M},
  journal={The Journal of educational research},
  volume={100},
  number={5},
  pages={311--323},
  year={2007},
  publisher={Taylor \& Francis}
}

@inproceedings{10.1145/3706598.3713341,
author = {Chen, Si and Xie, Jingyi and Wang, Ge and Wang, Haizhou and Cheng, Haocong and Huang, Yun},
title = {From Scores to Careers: Understanding AI’s Role in Supporting Collaborative Family Decision-Making in Chinese College Applications},
year = {2025},
isbn = {9798400713941},
publisher = {Association for Computing Machinery},
address = {New York, NY, USA},
url = {https://doi.org/10.1145/3706598.3713341},
doi = {10.1145/3706598.3713341},
booktitle = {Proceedings of the 2025 CHI Conference on Human Factors in Computing Systems},
articleno = {256},
numpages = {20},
location = {
},
series = {CHI '25}
}

@article{adshead2008educational,
  title={Educational decision-making: Rationality and the impact of time},
  author={Adshead, Lesley and Jamieson, Anne},
  journal={Studies in the Education of Adults},
  volume={40},
  number={2},
  pages={143--159},
  year={2008},
  publisher={Taylor \& Francis}
}

@inproceedings{sarma2025more,
  title={More forecasts, more (decision) problems: How uncertainty representations for multiple forecasts impact decision making},
  author={Sarma, Abhraneel and Hedayati, Maryam and Kay, Matthew},
  booktitle={Proceedings of the 2025 CHI Conference on Human Factors in Computing Systems},
  pages={1--14},
  year={2025}
}

@incollection{fineman2016taking,
  title={Taking children's interests seriously},
  author={Fineman, Martha Albertson},
  booktitle={What Is Right for Children?},
  pages={229--237},
  year={2016},
  publisher={Routledge}
}

@article{paez2020analysis,
  title={Analysis of the relationship between psychological well-being and decision making in adolescent students},
  author={P{\'a}ez-Gallego, Javier and Gallardo-L{\'o}pez, Jos{\'e} Alberto and L{\'o}pez-Noguero, Fernando and Rodrigo-Moriche, Mar{\'\i}a Pilar},
  journal={Frontiers in psychology},
  volume={11},
  pages={1195},
  year={2020},
  publisher={Frontiers Media SA}
}

@article{kim2017review,
  title={Review of family financial decision making: Suggestions for future research and implications for financial education.},
  author={Kim, Jinhee and Gutter, Michael S and Spangler, Taylor},
  journal={Journal of Financial Counseling and Planning},
  volume={28},
  number={2},
  pages={253--267},
  year={2017},
  publisher={ERIC}
}

@article{kozak2012influences,
  title={Who influences aspects of family decision making?},
  author={Kozak, Metin and Karadag, Levent},
  journal={International Journal of Culture, Tourism and Hospitality Research},
  volume={6},
  number={1},
  pages={8--20},
  year={2012},
  publisher={Emerald Group Publishing Limited}
}

@article{sheldon1996use,
  title={The use and interpretation of the Friedman test in the analysis of ordinal-scale data in repeated measures designs},
  author={Sheldon, Michael R and Fillyaw, Michael J and Thompson, W Douglas},
  journal={Physiotherapy Research International},
  volume={1},
  number={4},
  pages={221--228},
  year={1996},
  publisher={Wiley Online Library}
}

@article{gibbs2007thematic,
  title={Thematic coding and categorizing},
  author={Gibbs, Graham R},
  journal={Analyzing qualitative data},
  volume={703},
  number={38-56},
  year={2007}
}

@article{de2025cognitive,
  title={Cognitive forcing for better decision-making: reducing overreliance on AI systems through partial explanations},
  author={de Jong, Sander and Paananen, Ville and Tag, Benjamin and van Berkel, Niels},
  journal={Proceedings of the ACM on Human-Computer Interaction},
  volume={9},
  number={2},
  pages={1--30},
  year={2025},
  publisher={ACM New York, NY, USA}
}

@misc{deepseek2025v32,
  author = {{DeepSeek}},
  title = {{DeepSeek-V3.2} Release},
  year = {2025},
  url = {https://api-docs.deepseek.com/news/news251201/}
}

@misc{openai2024gpt4o,
  author = {{OpenAI}},
  title = {Hello {GPT-4o}},
  year = {2024},
  url = {https://openai.com/index/hello-gpt-4o/}
}

@misc{xiaohongshu_platform,
  author = {{Xiaohongshu}},
  title = {{Xiaohongshu} Platform Terms},
  url = {https://school.xiaohongshu.com/rule/detail/36078}
}

@inproceedings{conklin1988gibiscscw,
  author = {Conklin, Jeff and Begeman, Michael L.},
  title = {{gIBIS}: A Hypertext Tool for Exploratory Policy Discussion},
  booktitle = {Proceedings of the 1988 ACM Conference on Computer-Supported Cooperative Work},
  year = {1988},
  doi = {10.1145/62266.62278}
}

@misc{kialo_pro_con_example,
  author = {{Kialo}},
  title = {Strict Moderation Rules on {Kialo} Limit the Production of Spam or Inaccurate Information},
  url = {https://www.kialo.com/strict-moderation-rules-on-kialo-limit-the-production-of-spam-or-inaccurate-information-61048.495}
}

@article{larkin1987diagram,
  author = {Larkin, Jill H. and Simon, Herbert A.},
  title = {Why a Diagram is (Sometimes) Worth Ten Thousand Words},
  journal = {Cognitive Science},
  year = {1987},
  volume = {11},
  number = {1},
  pages = {65--100},
  doi = {10.1111/j.1551-6708.1987.tb00863.x}
}

\newpage
\appendix
\renewcommand{\thesection}{Appendix~\Alph{section}}
\section{Questionnaire Items and Responses}
\label{appendix:exp}

\begin{figure}[H]
  \centering
  \includegraphics[width=\linewidth,height=0.78\textheight,keepaspectratio]{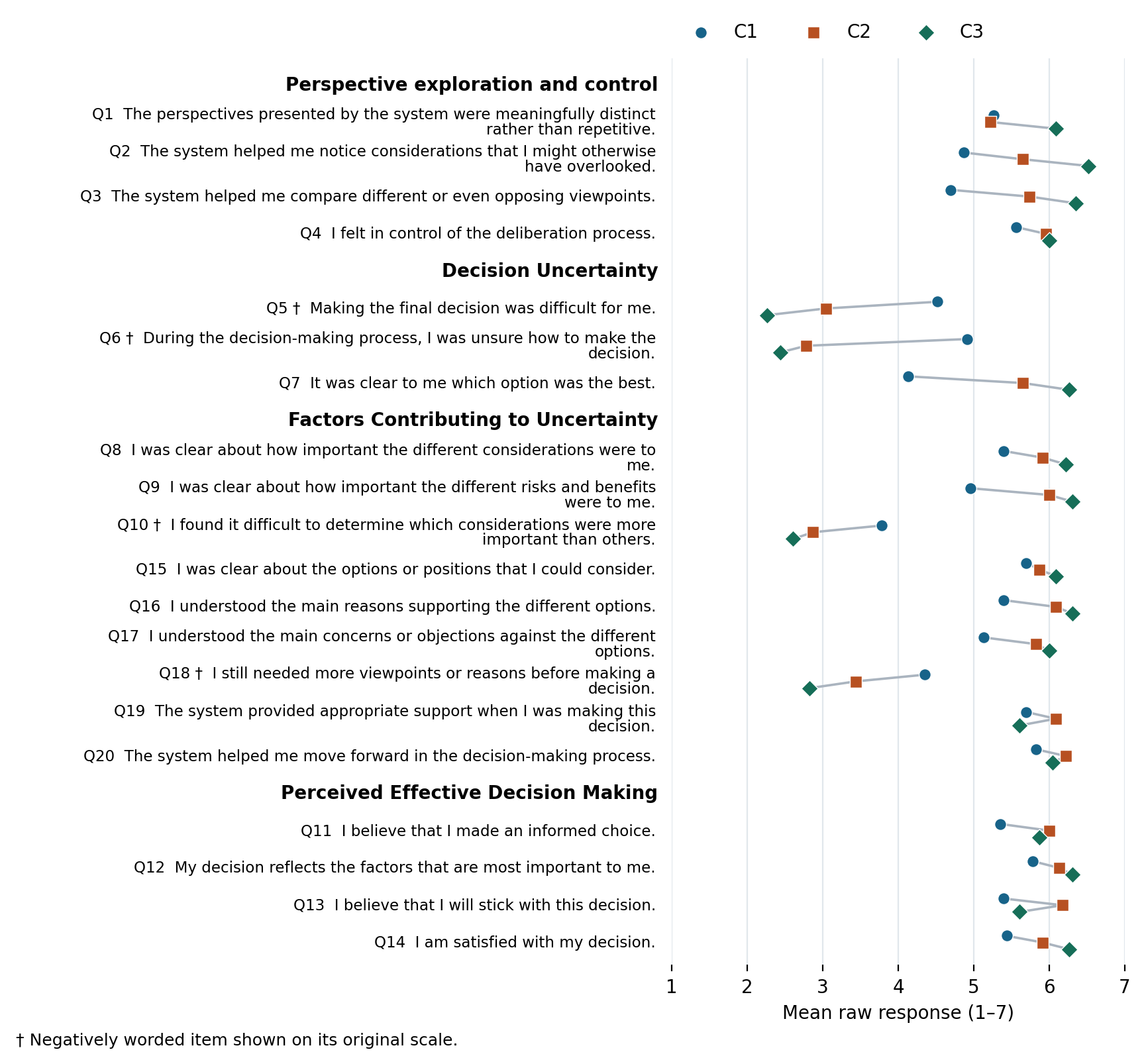}
  \caption{Mean raw scores for all 20 questionnaire items across C1, C2, and C3, calculated from the available questionnaire responses. A dagger marks negatively worded items, which are shown on their original response scale.}
  \Description{A dot plot reports three condition means for each questionnaire item on a scale from 1 to 7. Items are grouped by questionnaire dimension.}
  \label{fig:scale-items}
\end{figure}

Participants answered 20 items on a 7-point Likert scale (1 = strongly disagree, 7 = strongly agree). Figure~\ref{fig:scale-items} presents each item in full alongside its mean raw scores.

\section{\texorpdfstring{DtDTree Construction Pseudocode}{DtDTree Construction Pseudocode}}
\label{app:dtdtree-pseudocode}

\begin{algorithm}[H]
  \caption{DtDTree construction and feedback-guided expansion}
  \label{alg:dtdtree-construction}
  \Description{The system starts with the user question and an empty feedback set. Each round generates arguments, updates and displays the tree, then uses node feedback to determine how many arguments to add in the next round.}
  \begingroup
  \small
  \renewcommand\algorithmicrequire{\textbf{Input:}}
  \renewcommand\algorithmicensure{\textbf{Output:}}
  \begin{algorithmic}[1]
    \REQUIRE User question \(q\)
    \ENSURE Debate tree \(T\)
    \STATE \(T \gets \mathrm{InitializeTree}(q)\)
    \STATE \(P \gets \varnothing\)
    \LOOP
      \STATE \(D \gets \mathrm{DebateAgent}(q,T,P)\)
      \STATE \(T \gets \mathrm{ModeratorAgent}(T,D)\)
      \STATE \(\mathrm{Display}(T)\)
      \STATE Wait for the user to select \textit{Next Round}.
      \STATE \(P \gets \mathrm{CollectNodeFeedback}(T)\)
      \STATE Use \(g\) to set expansion counts for labeled nodes in the next round.
    \ENDLOOP
  \end{algorithmic}
  \endgroup
\end{algorithm}

\raggedbottom
\section{Node-Level Steering}

\begin{figure}[H]
    \centering
    \includegraphics[width=\linewidth,height=0.45\textheight,keepaspectratio]{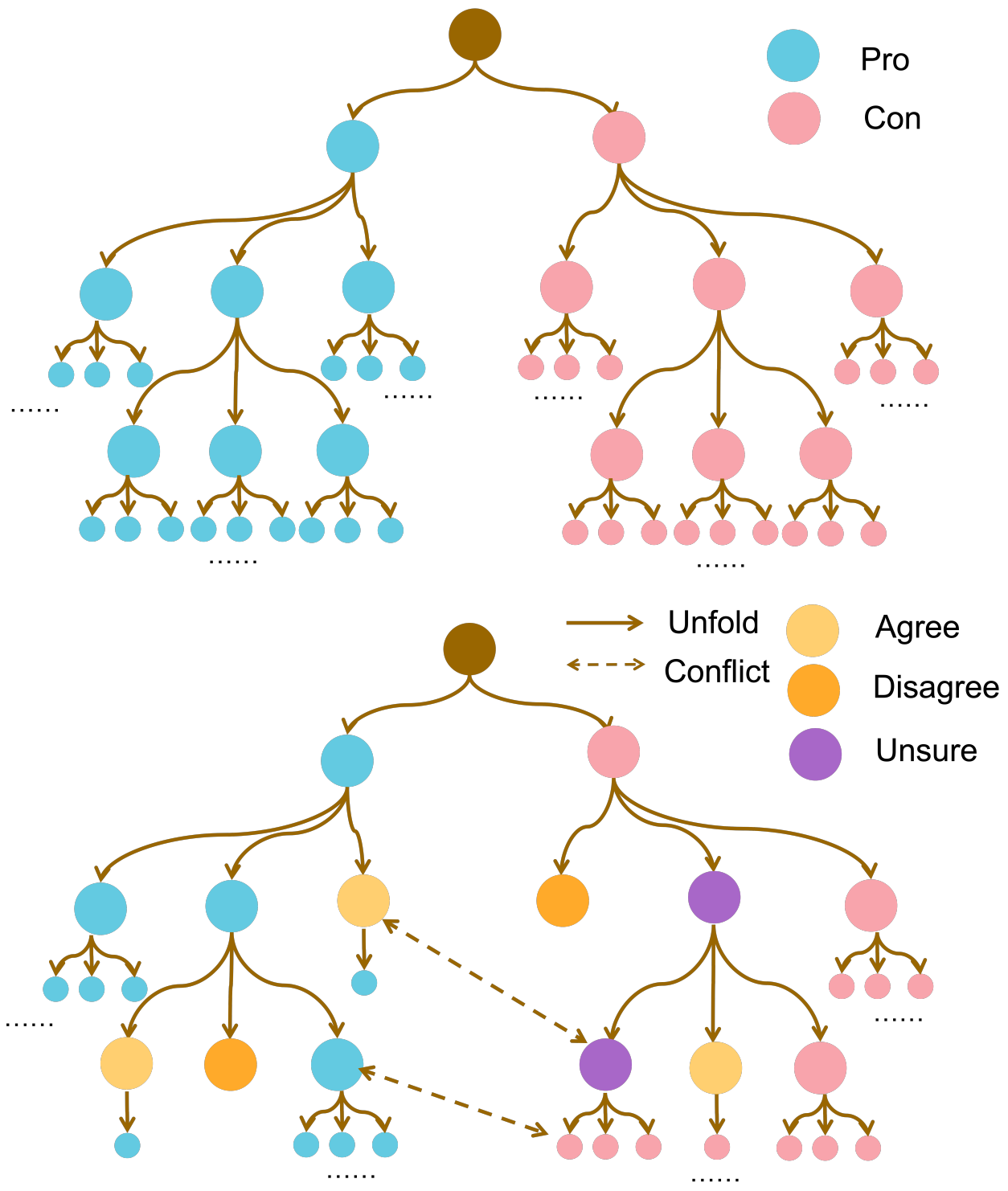}
    \caption{Default expansion (top) and feedback-guided expansion (bottom). Agree extends a branch, Disagree stops it, and Unsure prompts elaboration.}
    \Description{The upper tree expands by default. The lower tree shows how feedback changes individual branches. Agreement extends a branch, disagreement stops it, and uncertainty prompts further explanation.}
    \label{fig:Contrast}
\end{figure}

\section{\texorpdfstring{Condition and Task Order}{Condition and Task Order}}
\label{app:participant-session-order}

\begin{table}[H]
  \centering
  \caption{Condition and task order by participant.}
  \label{tab:participant-session-order}
  \Description{Each row lists a participant. For each of the three rounds, the table reports the assigned condition and task.}
  \begingroup
  \small
  \setlength{\tabcolsep}{2pt}
  \begin{tabular}{lcccccc}
    \toprule
    & \multicolumn{2}{c}{Round 1} & \multicolumn{2}{c}{Round 2} & \multicolumn{2}{c}{Round 3} \\
    \cmidrule(lr){2-3}\cmidrule(lr){4-5}\cmidrule(lr){6-7}
    Participant & Condition & Task & Condition & Task & Condition & Task \\
    \midrule
P01 & C2 & B & C3 & C & C1 & A \\
P02 & C3 & A & C2 & C & C1 & B \\
P03 & C1 & C & C3 & B & C2 & A \\
P04 & C3 & B & C1 & A & C2 & C \\
P05 & C2 & C & C1 & A & C3 & B \\
P06 & C1 & A & C2 & B & C3 & C \\
P07 & C3 & C & C1 & B & C2 & A \\
P08 & C2 & A & C1 & C & C3 & B \\
P09 & C1 & B & C3 & A & C2 & C \\
P10 & C2 & C & C3 & A & C1 & B \\
P11 & C3 & B & C2 & C & C1 & A \\
P12 & C1 & A & C3 & C & C2 & B \\
P13 & C1 & C & C2 & A & C3 & B \\
P14 & C2 & B & C1 & A & C3 & C \\
P15 & C3 & A & C2 & B & C1 & C \\
P16 & C3 & C & C2 & B & C1 & A \\
P17 & C1 & B & C3 & C & C2 & A \\
P18 & C2 & A & C1 & B & C3 & C \\
P19 & C3 & B & C2 & A & C1 & C \\
P20 & C1 & C & C2 & B & C3 & A \\
P21 & C3 & A & C1 & C & C2 & B \\
P22 & C2 & C & C3 & A & C1 & B \\
P23 & C1 & A & C3 & B & C2 & C \\
P24 & C2 & B & C1 & C & C3 & A \\
    \bottomrule
  \end{tabular}
  \endgroup
\end{table}

\end{document}